\pdfoutput=1
\documentclass{midl}

\usepackage{booktabs}
\usepackage{array}
\newcommand{\stackhead}[2]{\begin{tabular}[b]{@{}r@{}}#1\\#2\end{tabular}}
\newcommand{\stackc}[2]{\begin{tabular}[t]{@{}c@{}}#1\\#2\end{tabular}}
\newcolumntype{L}[1]{>{\raggedright\arraybackslash}p{#1}}
\usepackage{xcolor}
\usepackage{placeins}
\newcommand*{\doi}[1]{doi:\,\href{https://doi.org/#1}{\nolinkurl{#1}}}


\graphicspath{{figs/}}
\makeatletter
\IfFormatAtLeastTF{2023-11-01}{}{%
\def\arxiv@tablename{table}%
\let\arxiv@makecaption\@makecaption
\def\@makecaption{\ifx\@captype\arxiv@tablename
\let\arxiv@listi\@listi\def\@listi{\arxiv@listi\parsep\z@skip}\fi\arxiv@makecaption}}
\makeatother
\input{macros}
\makeatletter
\def\pt@x#1 [#2]{#1}\newcommand{\pt}[1]{\expandafter\pt@x#1}
\def\ci@x#1 [#2]{[#2]}\newcommand{\ci}[1]{\expandafter\ci@x#1}
\makeatother

\jmlrvolume{-- Under Review}
\jmlryear{2027}
\jmlrworkshop{Full Paper -- MIDL 2027 submission}
\editors{Under Review for MIDL 2027}

\title[ExtentPVT]{ExtentPVT: Lesion-Size Coverage as a Correctable Determinant of
Cross-Centre Generalisation in Polyp Segmentation}

\midlauthor{\Name{Niran Nataraj} \Email{niran@g.ecc.u-tokyo.ac.jp}\\
\Name{Takugo Osakabe} \Email{osakabe@g.ecc.u-tokyo.ac.jp}\\
\Name{Zhinan Zhang} \Email{zhinanzhang@g.ecc.u-tokyo.ac.jp}\\
\Name{Kenji Kawashima} \Email{kkawa729@g.ecc.u-tokyo.ac.jp}\\
\addr Graduate School of Information Science and Technology, The University of Tokyo}

\hypersetup{pdftitle={ExtentPVT: Lesion-Size Coverage as a Correctable Determinant of Cross-Centre Generalisation in
Polyp Segmentation}, pdfauthor={Niran Nataraj, Takugo Osakabe, Zhinan Zhang, Kenji Kawashima},
pdfkeywords={Polyp segmentation, cross-centre generalisation, lesion size, training-data coverage, external validation,
colonoscopy}}

\begin{document}

\maketitle

\begin{abstract}
Polyp segmentation networks, which help endoscopists find polyps they might miss, are usually trained on a single
public dataset and often lose accuracy on external datasets from other patients and equipment. We show that on small
polyps this loss, commonly attributed to image appearance, stems largely from lesion sizes missing in training, which
are visible from annotations alone. In the widely used \Kv{} dataset, only \ExKvTrainLtOne\pct{} of masks cover
less than 1\pct{} of the frame, compared with \ExEtisLtOne\pct{} in \mbox{ETIS-Larib} and \ExPgHeldMin{} to
\ExPgHeldMax\pct{} at three PolypGen centres. On an external dataset, five \mbox{\Kv-trained} networks scored
\pt{\CliffSmallPvtMagFullOne} to \pt{\CliffSmallRthirtyfourMagFullOne} points lower in Dice similarity coefficient
(Dice, 0 to 100) on small than on \mbox{mid-size} lesions. Controlled training interventions tie this drop to the
missing sizes. Removing small lesions from training, rather than an equal number of larger ones, lowered
\mbox{small-lesion} Dice on \mbox{held-out} \mbox{ETIS-Larib} by \pt{\EtisDSoneMagFullOne} points. Guided by a
\mbox{label-only} size audit of this gap, we propose ExtentPVT, which restores the missing sizes with frames from two
PolypGen centres and scale augmentation, training in under half an hour on one GPU. In a \mbox{pre-specified} test at
three \mbox{held-out} PolypGen centres, ExtentPVT substantially outperformed \mbox{Polyp-PVT} on lesions under 2\pct{}
of the frame, raising Dice from \XpvtBandRZeroDice{} to \XpvtBandFullDice{} and halving missed lesions
(\XpvtBandRZeroMiss\pct{} to \XpvtBandFullMiss\pct), with no \mbox{mid-size} loss and no added inference cost. On two
further test sets unrelated to all training data, the size audit forecast the \mbox{small-lesion} drop from masks alone
before any model ran, and ExtentPVT raised Dice under 2\pct{} by \pt{\FarSmallDice} points on
\mbox{FAR-POLYP-SEG} (\FarPatN{} patients), with no more false positives on normal mucosa, and by \pt{\PbsXpvt} points
on \mbox{Polyp-Box-Seg}. Extended with \mbox{box-labelled} video frames, \mbox{ExtentPVT-V} detected
\mbox{histology-confirmed} diminutive polyps in more frames of \mbox{held-out} colonoscopy videos than ExtentPVT, with
about a third fewer false positives on polyp frames. Because annotations alone forecast where \mbox{cross-centre}
accuracy will fall, external validation should include a size audit and report accuracy by lesion size.
\end{abstract}

\begin{keywords}
Polyp segmentation, cross-centre generalisation, lesion size, training-data coverage, external validation,
colonoscopy
\end{keywords}
\noindent Code, checkpoints and the size audit: \url{https://github.com/felirox/ExtentPVT}.

\section{Introduction}\label{sec:intro}

About a quarter of adenomas are missed at colonoscopy~\cite{zhao2019magnitude}, and these misses have driven the
development of computer-aided systems that detect and segment polyps during the examination. These systems are
typically trained on a public dataset collected at a single clinical \emph{centre}, and their
accuracy falls at centres that contributed no training data~\cite{ali2023multi,ali2024assessing}. The loss is
usually attributed to a shift in image appearance and addressed by randomising intensity, texture or background
during training~\cite{ouyang2023causality,su2023rethinking,ma2024generalize,lin2026improving,huang2026freqpolyp}.
Small polyps are handled separately, mostly within the architecture, through scale-aware
modules~\cite{lou2023caranet,huang2026scanet}. Neither line of work examines training-set
lesion sizes.

\begin{figure}[tb]
\centering
\includegraphics[width=\textwidth]{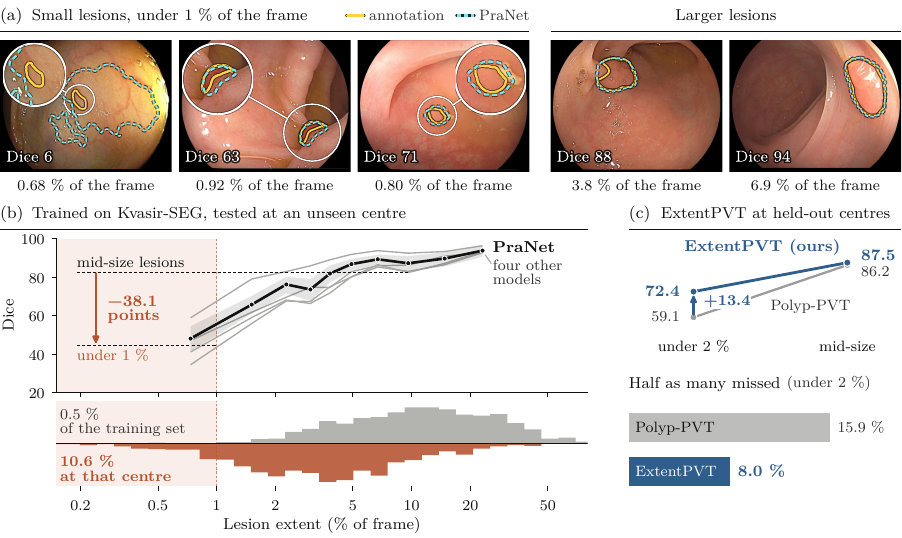}
\caption{\textbf{A training-set size gap drives cross-centre loss, and ExtentPVT corrects it.} (a)~Frames from an
unseen centre (\Bx), with the annotation in yellow, the prediction of \Kv-trained PraNet in cyan and small lesions
enlarged in the circles. (b)~Dice against lesion extent for PraNet (shaded 95\pct{} interval) and four other models,
above extent histograms. (c)~At three held-out PolypGen centres, ExtentPVT raises small-lesion Dice and reduces missed
lesions by half compared with Polyp-PVT (Table~\ref{tab:polypgen}).}\label{fig:teaser}
\end{figure}

A polyp occupies a small fraction of the frame when it is diminutive (5\,mm or less) or seen from a distance. In
the \Kv{} dataset~\cite{jha2020kvasir}, one of the most widely used training sets, only
\ExKvTrainLtOne\pct{} of the masks cover less than 1\pct{} of the frame (Fig.~\ref{fig:teaser}). In the
ETIS-Larib (ETIS) dataset~\cite{silva2014toward}, this share is \ExEtisLtOne\pct{}, and at three
centres of the multi-centre PolypGen dataset~\cite{ali2023multi} it ranges from \ExPgHeldMin{} to
\ExPgHeldMax\pct{}. A \Kv-trained model has thus seen few of the small lesions common
at other centres.

We ask whether this gap in \emph{size coverage} accounts for the accuracy lost across centres, forecasts it from labels
alone, and allows a training-time correction. We introduce a label-only \emph{size audit} and ExtentPVT
(Fig.~\ref{fig:extentpvt}), which restores missing lesion sizes in training at no added inference cost. To our
knowledge, this is the first study to test by intervention whether the lesion sizes of a polyp training set cause
cross-centre failure, and to validate a size-based correction at held-out centres. We make four contributions.

\begin{itemize}
\item We define training-set size coverage and its gap to a target centre (Eqs.~\ref{eq:coverage} and~\ref{eq:gap}), map
both across the public polyp datasets, and show across five trained networks and \RfN{} published methods (\RfYearMin{}
to \RfYearMax) that accuracy at unseen centres is lowest where coverage is lowest (Sect.~\ref{sec:res-audit}). Using
labels alone, this size audit forecast the small-lesion drop on two unrelated test sets before any model was run
(Sect.~\ref{sec:res-xpvt}), and Sect.~\ref{sec:discussion} sets it out as a four-step procedure.
\item We show by intervention that coverage is a determinant of cross-centre loss. Removing small lesions from training,
rather than as many larger ones, lowered small-lesion Dice at a held-out centre by \pt{\EtisDSoneMagFullOne} points. In
development tests, rescaling retained lesions into the missing sizes outperformed repeating them unchanged
(Sect.~\ref{sec:res-cause}). Across \RhoSmallN{} PraNet configurations, coverage computed before training predicted the
small-lesion gain at a held-out centre (Spearman \pt{\EtisEthreeFull}, Sect.~\ref{sec:res-dose}).
\item We propose ExtentPVT, which restores missing sizes with frames from two centres and scale augmentation, training
in under half an hour on one GPU at no added inference cost. At three held-out centres, ExtentPVT substantially
outperformed Polyp-PVT~\cite{dong2023polyppvt} in Dice similarity coefficient (Dice) by \pt{\XpvtHOneDice} points under
2\pct{} (\pt{\XpvtSmallDice} under 1\pct), halved missed lesions with no mid-size loss, and raised Dice under 2\pct{} by
\pt{\FarSmallDice} and \pt{\PbsXpvt} points on two further unrelated sets and by \pt{\XpvtHFiveDice} on SAM2-UNet
(post hoc, Sect.~\ref{sec:res-xpvt}). Extended with box-labelled video, ExtentPVT-V raised
diminutive-polyp detection over ExtentPVT, with about a third fewer false positives on polyp frames, at two held-out
centres (Sect.~\ref{sec:res-video}).
\item We show in development tests that restoring size coverage outperformed network, test-time, resolution and
loss-weighting changes. With training data fixed, none of five alternative encoders or the decoder, tiled-inference and
loss-weighting variants improved both still-image test sets, doubling video resolution gave no recall gain, and added
frames improved DINOv2 ViT-L by more than upgrading to that foundation encoder itself (Sect.~\ref{sec:res-arch}).
\end{itemize}

\textbf{Related work.} In object detection, size differences between datasets are a
recognised source of domain shift, narrowed by rescaling training data towards the object sizes of
the target domain~\cite{wang2020train,yu2020scale} or, when the target is unknown, by random
scaling~\cite{yang2021st3d}. In polyp segmentation, size distributions have been described per centre and accuracy reported by polyp size~\cite{ali2023multi,mei2025survey}, but the sizes in the training set have not been
related to the accuracy lost at other centres, although text-guided models take mostly lesion extent from their captions~\cite{nataraj2026leakage}. Generative models can add labelled training images~\cite{nataraj2025organ}. \citet{safran2026dualgen} synthesise small, flat polyps with a mask-conditional generative adversarial network and report a gain on the small-polyp subset of a within-dataset split, but do not compare training and target lesion sizes or report accuracy by size at held-out centres. EndoCV2021 entries used multi-centre training and scale augmentation for generalisation~\cite{ali2024assessing}, and we show that their small-lesion benefit depends on the sizes they add. Overlap metrics penalise a boundary error of a given width more heavily on a small
lesion~\cite{reinke2024understanding}, so we compare interventions on identical test lesions and confirm ExtentPVT's
gain with a boundary score that weighs a fixed-width error equally across lesion sizes.

\section{Study design}\label{sec:design}

\textbf{Size coverage.} In this paper, lesion size means \emph{extent}, the share of the frame, in per
cent, that the lesion mask covers. Extent varies with camera distance as well as polyp size. In development video, every polyp was at times under 1\pct, and detection followed extent, not millimetres
(Sect.~\ref{sec:res-video}). With an $H \times W$ frame and mask $m$ for image $x$,
\begin{equation}
e(x) \;=\; \frac{100}{HW}\sum_{i,j} m_{ij} \quad [\%]. \label{eq:extent}
\end{equation}
The \emph{size coverage} of a dataset $\mathcal{D}$ on a band of extents $B = [a, b)$ is the share of its lesions
that fall in that band. Because networks are trained on augmented samples, we define coverage under
the augmentation policy $\pi$ of the training pipeline as
\begin{equation}
C_{\mathcal{D},\pi}(B) \;=\; \frac{1}{|\mathcal{D}|}\sum_{x \in \mathcal{D}}
\mathbb{E}_{t \sim \pi}\,\mathbf{1}\!\left[\,e(t(x)) \in B\,\right]. \label{eq:coverage}
\end{equation}
Without augmentation, or with the whole-frame multi-scale training of our common protocol (Appendix~\ref{app:impl}), $C$ reduces to the share of masks in $B$, which the labels
alone determine. The \emph{coverage gap} of a training set $\mathcal{S}$ relative to test data $\mathcal{T}$ from a target
centre is
\begin{equation}
G(B) \;=\; C_{\mathcal{T}}(B) - C_{\mathcal{S},\pi}(B). \label{eq:gap}
\end{equation}
The \emph{size audit} computes $G$ across the whole size range. To define the bands, we divided the \MSBandN{} lesions in
the original test splits of five still-image datasets (\Kv, \Bk, CVC-ClinicDB, CVC-ColonDB and CVC-300) into ten
bands with equal numbers of lesions. A lesion is
\emph{small} when $e < 1\pct$. Some comparisons use the wider cut-off $e < 2\pct$, which spans the two lowest bands, and say so.
Lesions in bands 3 to 8 (about 2 to 12\pct) are \emph{mid-size}. Writing
$\mathrm{Dice}(x) \in [0, 100]$ for the Dice similarity coefficient of lesion $x$ and $\mathcal{T}_B$ for the test
lesions in band $B$, we define the \emph{small-lesion drop} and the \emph{miss rate} of a model as
\begin{equation}
\Delta_{\mathrm{small}} \;=\; \frac{1}{6}\sum_{k=3}^{8} \overline{\mathrm{Dice}}\big(\mathcal{T}_{B_k}\big) -
\overline{\mathrm{Dice}}\big(\mathcal{T}_{e<1}\big), \qquad
\mathrm{Miss}(B) \;=\; \frac{100}{|\mathcal{T}_B|}\sum_{x \in \mathcal{T}_B} \mathbf{1}\!\left[\mathrm{Dice}(x) < 10\right].
\label{eq:drop}
\end{equation}
A lesion counts as missed when its Dice is below 10. Scaling a frame by a factor $s$ on a canvas of fixed
size changes the extent as
\begin{equation}
e \;\mapsto\; s^{2} e, \qquad\text{so a lesion of extent } e \text{ reaches a target } e^{*} \text{ at } s = \sqrt{e^{*}/e}.
\label{eq:scale}
\end{equation}
The interventions below use Eq.~\ref{eq:scale} to move lesions into bands where $G > 0$.

\textbf{Data} (Appendix Table~\ref{tab:data}). To isolate training-set coverage, we trained each model in our controlled
still-image comparisons on a single source dataset, either \Kv~\cite{jha2020kvasir} or \Bk~\cite{lan2021neounet}, using
a public split~\cite{koleilat2026medclipseg}. \Kv{}
contains almost no small lesions, whereas in \Bk{} they make up \ExBkTrainLtOne\pct{} of the masks. The pair lets us
test both directions, since one training set lacks small lesions and the other has small lesions that we
can remove. We held out ETIS, three PolypGen centres and two sets unrelated to all of our training data,
FAR-POLYP-SEG~\cite{lalinia2026far} and Polyp-Box-Seg~\cite{chen2022polypboxseg}. All other still-image test sets were
\emph{development} sets, used throughout the study, chiefly \Bx{} (the \Bk{} training and validation images, on which
we tested \Kv-trained models) and an \emph{external pool} of mostly CVC test sets. Two other PolypGen centres
provided additional training frames. For video, we used REAL-Colon~\cite{biffi2024realcolon} and KUMC~\cite{li2021kumc},
both annotated with bounding boxes, and held out two REAL-Colon centres and LDPolypVideo~\cite{ma2021ldpolypvideo}.

\textbf{Models.} Our main analysis model is PraNet~\cite{fan2020pranet}. To test the findings beyond
PraNet, we repeated the measurements with U-Nets on ResNet-50 and ResNet-34 encoders, Polyp-PVT and
nnU-Net~\cite{isensee2021nnu}. All models except nnU-Net were trained under a common protocol with five seeds
(Appendix~\ref{app:impl}), and PraNet was also trained with a standard augmentation pipeline of flips,
rotations, colour changes and blur. Appendix Table~\ref{tab:grid} lists the model used for each intervention.{} nnU-Net ran in its default 2-D configuration, which does not resample images, so a lesion can differ in pixel size between training and test. We therefore also report its results with test
images rescaled to its training pixel scale.

\begin{figure}[tb]
\centering
\includegraphics[width=\textwidth]{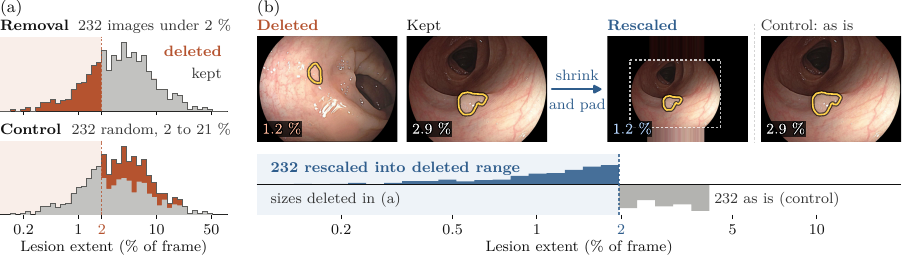}
\caption{\textbf{Controlled removal and restoration of small lesions.} (a)~\Bk{} training images ordered by lesion size,
with deleted small lesions coloured. (b)~Rescaling retained images into the removed size range restores small-lesion
coverage, whereas the control repeats the same images unchanged (Table~\ref{tab:cause}).}\label{fig:cause}
\end{figure}

\textbf{Interventions on size coverage} (Fig.~\ref{fig:cause}). \emph{Removal} deletes from the \Bk{} training set
every image whose lesion covers less than 2\pct{} of the frame. Its control deletes as many images,
drawn at random from those whose lesion covers 2 to 21\pct{} of the frame, so both models train on equally many images
for equally many steps, as extra training alone can pass for a gain~\cite{nataraj2026phantomgate}. \emph{Restoration},
which we ran with nnU-Net, pairs each removed lesion with a retained image and rescales that image on a padded canvas to give its lesion the extent of the removed one (Eq.~\ref{eq:scale}). Padding replicates the edge pixels or, as a robustness check, fills the canvas with their median value. The control adds the same retained images as often, but at their original size,
so the two conditions show the same lesions equally often, at different
sizes. \emph{Scale augmentation} zooms the frame out (shrink and pad) or in (crop and
enlarge) during training. Zoom-out moves lesions towards the missing sizes, zoom-in moves them away, and the random-direction form chooses either.

\begin{figure}[tb]
\centering
\includegraphics[width=\textwidth]{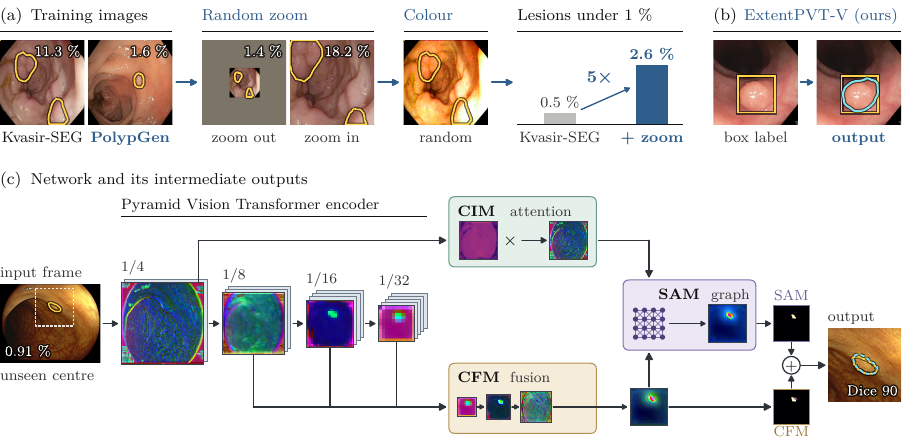}
\caption{\textbf{ExtentPVT restores size coverage at no inference cost.} (a)~Training combines \Kv{}, frames from two
PolypGen centres, and random zoom and colour changes, with zoom alone raising \Kv{} coverage under 1\pct{} of the frame
from \CovKvNone\pct{} to \CovKvSym\pct. (b)~ExtentPVT-V segments a small polyp after adding box-only video frames
in training (REAL-Colon centre 001, chosen after held-out evaluation, CC BY-NC-SA 4.0). (c)~The network of ExtentPVT and its
intermediate outputs on one development frame.}\label{fig:extentpvt}
\end{figure}

\textbf{ExtentPVT} (Fig.~\ref{fig:extentpvt}). \emph{Training data.} Guided by the size audit, ExtentPVT closes \Kv's
small-lesion gap with three additions that use no target data, the first two restoring missing sizes. First, we add the
\XpvtAddedN{} frames of PolypGen centres C1 and C2, real images that include small lesions. Second, scale augmentation
zooms half the samples in or out at random, so lesions also appear at sizes neither dataset contains, raising \Kv{}
coverage under 1\pct{} (Eq.~\ref{eq:coverage}) from \CovKvNone\pct{} to \CovKvSym\pct. Third, colour augmentation varies brightness,
contrast, saturation, hue and gamma. \emph{Network.} ExtentPVT builds on the architecture of
Polyp-PVT~\cite{dong2023polyppvt}. A Pyramid Vision Transformer (PVTv2-b2) encoder feeds a cascaded fusion module (CFM)
over its three deeper scales and a camouflage identification module (CIM) that refines the finest scale with attention.
A similarity aggregation module (SAM) combines both by graph convolution, and the output sums the CFM and SAM maps
(Fig.~\ref{fig:extentpvt}c). ExtentPVT trains in under half an hour on one GPU (Appendix~\ref{app:impl}) and, because
its additions act only in training, adds no inference cost. Comparing ExtentPVT with \Kv-trained Polyp-PVT measures the
three additions, and each ablation removes one. Scale augmentation alone adds no images or steps, isolating the change
in lesion sizes.

\textbf{ExtentPVT-V for video.} Colonoscopy video contains abundant small lesions (Fig.~\ref{fig:atlas}), annotated with
bounding boxes rather than pixel masks. ExtentPVT-V turns these box labels into segmentation supervision by using
ExtentPVT to outline the lesion inside each annotated box in
frames from REAL-Colon centres 002 and 003 and from KUMC. These frames then join the training set with the outlines
as labels, and a distillation loss keeps the predictions of ExtentPVT-V close to those of two frozen teacher models
(Appendix~\ref{app:impl}). Figure~\ref{fig:extentpvt}b shows its output on a test frame. We compare ExtentPVT-V with ExtentPVT on the held-out REAL-Colon centres 001 and 004. A
box counts as detected when the prediction, thresholded at 0.5, covers at least 10\pct{} of the box area. The primary endpoint
is the detection rate for boxes of histology-confirmed diminutive polyps.

\textbf{Analysis.} For each held-out test set, we fixed and recorded the models, the endpoints and the success
criteria before evaluation, and ran each such analysis once. We call these analyses, and development tests fixed in advance, pre-specified. Results
without a success criterion fixed in advance are called descriptive, and analyses chosen after the data were seen, post hoc. Apart from the illustrative video frame of Fig.~\ref{fig:extentpvt}b, the main-text example frames
were selected by rules fixed before any frame was viewed (Appendix~\ref{app:examples}). All intervals are 95\pct{} percentile bootstrap intervals
that resample image clusters and seeds. A cluster groups the frames of one sequence with their
near-duplicates, or for FAR-POLYP-SEG the frames of one patient. Where a family of primary comparisons was defined, we applied the Holm
correction~\cite{holm1979simple}, and primary tests are marked $\dagger$ in the tables. For the comparison marked $\ddagger$ we also checked whether
the whole interval lies within $\pm3$ Dice points.

\FloatBarrier
\section{Results}\label{sec:results}

\subsection{Coverage gaps and the small-lesion drop}\label{sec:res-audit}

\begin{figure}[tb]
\centering
\includegraphics[width=\textwidth]{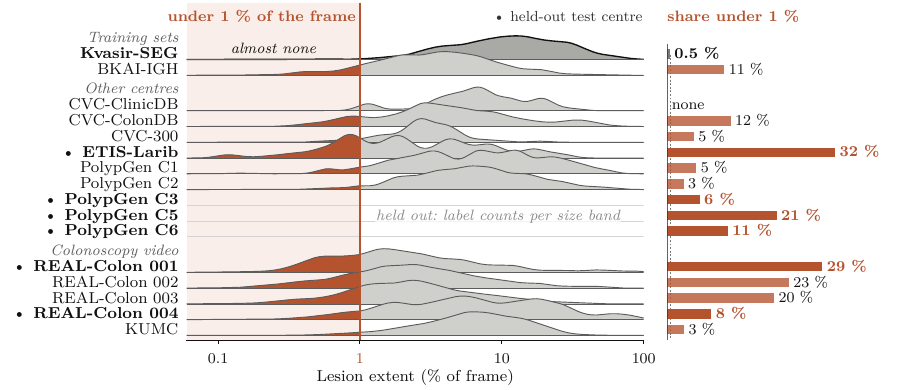}
\caption{\textbf{Small-lesion coverage gaps across public polyp datasets.} (Left) Lesion extent in each dataset
(kernel density over log extent, each curve scaled to its own peak), with lesions under 1\pct{} of the frame
coloured. (Right) Share of each dataset that these small lesions make up, nearly absent in \Kv{} yet common at external
centres and in video. Video sets show box extent, and for held-out PolypGen only band counts were used.}\label{fig:atlas}
\end{figure}

Figure~\ref{fig:atlas} maps the size coverage of the public datasets. The \Kv{} training set has almost no small
lesions, and several other still-image sets have few (CVC-ClinicDB's test set has none). Small lesions,
by contrast, make up \ExEtisLtOne\pct{} of ETIS, up to \ExPgHeldMax\pct{} of one PolypGen centre and up to
\ExRcMax\pct{} of the annotated frames of one REAL-Colon centre. For a model trained on \Kv, the coverage gap of
Eq.~\ref{eq:gap} for lesions under 1\pct{} therefore reaches \ExGapEtis{} percentage points at ETIS, \ExGapBkx{} at
\Bx{} and up to \ExGapPg{} at the held-out PolypGen centres.

\begin{table}[t]
\centering
\caption{Small-lesion drop of models trained on \Kv{} and tested on the unseen centre \Bx, defined as Dice on mid-size lesions
minus Dice on lesions under 1\pct{} of the frame (\CliffSmallN{} small lesions), with 95\pct{} confidence intervals
(CI). DINOv2 was run with three seeds (Appendix~\ref{app:arch}). The bottom rows compare, on the held-out ETIS centre, the \Kv-trained model with the \Bk-trained model on the same
\EtisPEoneN{} small-lesion images. $\dagger$: pre-specified primary test, criterion met.}\label{tab:drop}
\begin{tabular}{@{}llrl@{}}
\toprule
Model & Training & Drop & 95\pct{} CI \\
\midrule
PraNet$^\dagger$ & common protocol & \pt{\CliffSmallMagFullOne} & \ci{\CliffSmallMagFullOne} \\
PraNet, five further seeds & common protocol & \pt{\XFoneMagFullOne} & \ci{\XFoneMagFullOne} \\
PraNet & standard augmentation & \pt{\StdCliffSmallFreshMagFullOne} & \ci{\StdCliffSmallFreshMagFullOne} \\
U-Net, ResNet-50 & common protocol & \pt{\CliffSmallRfiftyMagFullOne} & \ci{\CliffSmallRfiftyMagFullOne} \\
U-Net, ResNet-34 & common protocol & \pt{\CliffSmallRthirtyfourMagFullOne} & \ci{\CliffSmallRthirtyfourMagFullOne} \\
Polyp-PVT & common protocol & \pt{\CliffSmallPvtMagFullOne} & \ci{\CliffSmallPvtMagFullOne} \\
nnU-Net & default configuration & \pt{\NNoneMagFullOne} & \ci{\NNoneMagFullOne} \\
nnU-Net & test images at the training pixel scale & \pt{\NNAdownDepthMagFullOne} & \ci{\NNAdownDepthMagFullOne} \\
DINOv2 ViT-L, LoRA & scale and colour augmentation & \pt{\VitDropKv} & \ci{\VitDropKv} \\
\midrule
\multicolumn{2}{@{}l}{ETIS, extra drop of the \Kv-trained model$^\dagger$} & \pt{\EtisPEoneMagFullOne} & \ci{\EtisPEoneMagFullOne} \\
\multicolumn{2}{@{}l}{ETIS, extra missed small lesions (percentage points)} & \pt{\EtisMissFullOne} & \ci{\EtisMissFullOne} \\
\bottomrule
\end{tabular}
\end{table}

Accuracy was lowest where coverage was lowest (Fig.~\ref{fig:teaser}b, Table~\ref{tab:drop}). The five standard
\Kv-trained networks in Table~\ref{tab:drop} scored \pt{\CliffSmallPvtMagFullOne} to
\pt{\CliffSmallRthirtyfourMagFullOne} Dice points lower on the small lesions of \Bx{} than on its mid-size ones, and
our PraNet missed about \MissSmallBaseZero\pct{} of small lesions but few mid-size ones. The drop persisted under
stronger augmentation and in self-configuring nnU-Net, and even a foundation-model encoder (DINOv2 ViT-L) trained with
scale and colour augmentation lost \VitDropKvPt{} points. The same drop appears in the released prediction maps of
\RfN{} published methods spanning a decade (first released \RfYearMin{} to \RfYearMax), trained on \Kv{} and
CVC-ClinicDB (\RfCovLtOne\pct{} of masks under 1\pct{} of the frame). On CVC-ColonDB lesions
under 1\pct, Dice rose from \RfPraLtOne{} for PraNet to \RfPvtLtOne{} for Polyp-PVT, yet every method still scored \RfGapMin{} to
\RfGapMax{} points lower on these lesions than at mid-size. Among them are CaraNet~\cite{lou2023caranet}, designed for small
objects, and SAM2-UNet~\cite{xiong2024sam2unet}, built on the Segment Anything 2 encoder and the best of all at mid-size.
Run from their released checkpoints, \CkN{} of the methods dropped similarly on \Bx{} (Appendix~\ref{app:published}).

Scoring \Kv-trained and \Bk-trained PraNet on the same held-out ETIS images separates training-set coverage from the
intrinsic difficulty of small lesions. On identical test polyps, the model whose training set lacked small lesions had a
drop \pt{\EtisPEoneMagFullOne} points larger and missed more small lesions (Table~\ref{tab:drop}). Pixel scale does not
explain the drop either. With the \Bx{} test images halved, to about the pixel count of the \Kv{} training images,
nnU-Net's Dice rose on mid-size lesions only, so its drop widened.

\subsection{Coverage as a determinant: removal and restoration}\label{sec:res-cause}

\begin{table}[t]
\centering
\caption{Interventions on size coverage. Difference in Dice between each intervention and its control, on lesions
under 1\pct{} of the frame ($n = 62$ and $95$) or under 2\pct{} ($n = 111$, $268$ and \PfourSmallN). ETIS is held out, and the
other test sets, including the external pool (Appendix Table~\ref{tab:data}), are development sets. Indented rows use test images at the training pixel scale.
$\dagger$: pre-specified primary test, significant after Holm correction. $\ddagger$: naive repetition stayed below a
pre-specified 3-point gain, interval within $\pm3$ points. $\S$: pre-specified, added later (Appendix~\ref{app:late}).}\label{tab:cause}
\setlength{\tabcolsep}{4pt}
\begin{tabular}{@{}L{0.454\textwidth}L{0.196\textwidth}rrl@{}}
\toprule
Intervention vs.\ control & Model, test set & $n$ & $\Delta$ Dice & 95\pct{} CI \\
\midrule
\multicolumn{5}{@{}l}{\emph{Removing small lesions}} \\
Remove small vs.\ as many larger lesions$^\dagger$ & PraNet, ETIS & \EtisDSoneN & \pt{\EtisDSoneFullOne} & \ci{\EtisDSoneFullOne} \\
Remove small vs.\ as many larger lesions$^\dagger$ & nnU-Net, external pool & \RROneN & \pt{\RROneFullOne} & \ci{\RROneFullOne} \\
\quad at the training pixel scale & & \RROneN & \pt{\RvRemoveUp} & \ci{\RvRemoveUp} \\
Remove small vs.\ as many larger lesions$^\S$ & Polyp-PVT, PolypGen C1, C2 & \PfourSmallN & \pt{\PfourSmall} & \ci{\PfourSmall} \\
\midrule
\multicolumn{5}{@{}l}{\emph{Restoring the missing sizes}} \\
Rescale vs.\ repeat as often$^\dagger$ & nnU-Net, external pool & \RRTwoN & \pt{\RRTwoFullOne} & \ci{\RRTwoFullOne} \\
\quad at the training pixel scale & & \RRTwoN & \pt{\RvEdgeUp} & \ci{\RvEdgeUp} \\
Same, canvas padded with the median colour & nnU-Net, external pool & \RRThreeN & \pt{\RRThreeFullOne} & \ci{\RRThreeFullOne} \\
\quad at the training pixel scale & & \RRThreeN & \pt{\RvMedianUp} & \ci{\RvMedianUp} \\
Zoom-out vs.\ zoom-in$^\dagger$ & PraNet, ETIS & \EtisEtwoN & \pt{\EtisEtwoFullOne} & \ci{\EtisEtwoFullOne} \\
Zoom-out vs.\ zoom-in, five further seeds$^\dagger$ & PraNet, \Bx & \XFtwoN & \pt{\XFtwoFullOne} & \ci{\XFtwoFullOne} \\
Random-direction scale augmentation vs.\ none & PraNet, \Bx & \SymLiftSmallN & \pt{\SymLiftSmallFullOne} & \ci{\SymLiftSmallFullOne} \\
\midrule
\multicolumn{5}{@{}l}{\emph{Repeating the existing small lesions}} \\
Repeat small vs.\ larger lesions$^\ddagger$ & PraNet, \Bx & \DSfourN & \pt{\DSfourFullOne} & \ci{\DSfourFullOne} \\
\bottomrule
\end{tabular}
\end{table}

Removing small lesions from a training set that contained them lowered small-lesion accuracy (Table~\ref{tab:cause},
Fig.~\ref{fig:cause}). With the small lesions removed from \Bk, PraNet scored \pt{\EtisDSoneMagFullOne} points lower on
the small lesions of the held-out ETIS centre than when as many images with larger lesions were removed instead.
Unlike fixed-grid models such as PraNet, nnU-Net operates at native resolution and scored \pt{\RROneMagFullOne} points
lower on the external pool under the same control (difference \pt{\RvRemoveUp} points with test images rescaled to the training pixel scale).
Polyp-PVT was trained on \Bk{} in the same way and tested at PolypGen C1 and C2, which these
models had not seen (development). The model without small lesions scored
\pt{\PfourSmallMag} points lower on lesions under 2\pct{} and \pt{\PfourMidMag} higher at
mid-size, so each of the two models was more accurate at the sizes that its training set had kept.

The reverse experiment tests whether the sizes themselves matter or only how often a lesion is shown. For nnU-Net, we
restored the missing sizes by rescaling retained lesions into the removed range, and compared this with adding the
same lesions, equally often, at their original size. With the test images at the training pixel scale,
rescaling outperformed repetition by \pt{\RvEdgeUp} points, and by \pt{\RvMedianUp} with the canvas padded with the
median colour instead of the edge pixels. At the native pixel scale of the test images the margin was
\pt{\RRTwoFullOne} points, larger because only the models trained on rescaled images had seen lesions at the
pixel sizes of the lower-resolution external test images. Scale augmentation in PraNet, which resizes every
input, showed the same pattern. Zoom-out augmentation, which moves lesions towards the missing sizes, outperformed zoom-in
augmentation on the held-out ETIS centre, and again on \Bx{} (development) across five further seeds. To control for the context cropped away by zoom-in, a matched test in Sect.~\ref{sec:res-dose} holds zoom-out factors
and padding fixed. Random-direction scale augmentation, which requires no target data, raised small-lesion Dice on \Bx{}
by \pt{\SymLiftSmallFullOne} points. Repeating the few small lesions that \Kv{} already contains did no better than
repeating larger ones (within $\pm3$ points), confirming that the gain requires distinct small lesions rather than
oversampling.

\subsection{Coverage as a determinant: dose and response}\label{sec:res-dose}

\begin{figure}[tb]
\centering
\includegraphics[width=\textwidth]{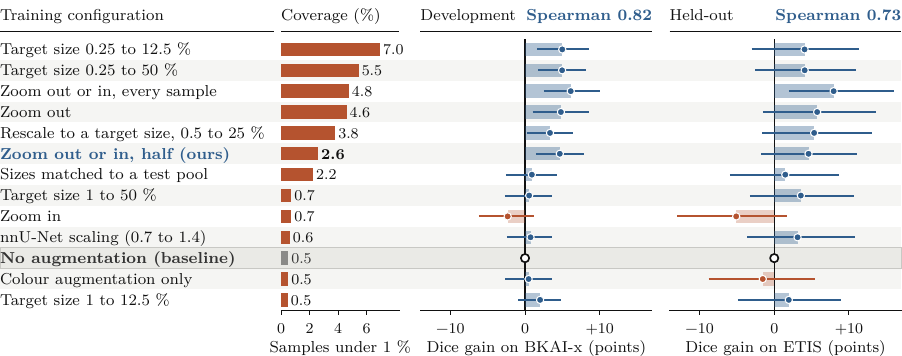}
\caption{\textbf{Size coverage computed before training tracks small-lesion gain across \RhoSmallN{} PraNet
configurations.} Configurations are ordered by coverage, the share of training samples with a lesion under 1\pct{} of
the frame after augmentation. Gain is the improvement in small-lesion Dice over no augmentation (open circle), with
95\pct{} intervals.}\label{fig:dose}
\end{figure}

Each intervention above compares two training sets. The coverage measure of Eq.~\ref{eq:coverage} allows a dose-response test.
It gives any training configuration a single value that can be computed before training. We computed it for \RhoSmallN{}
configurations that differ in the direction, range and frequency of scale augmentation, and plotted it against the
gain that each configuration gave on small lesions (Fig.~\ref{fig:dose}). Configurations with more small-lesion coverage
improved more. The relation held on \Bx{} (development, Spearman correlation \RhoSmallFull) and then on the held-out ETIS centre (\EtisEthreeFull), in a confirmatory
test pre-specified from the \Bx{} result. In these configurations, the small-lesion samples are rescaled views of many different
lesions. Repeating a dataset's few existing small lesions raises coverage without the gain (Table~\ref{tab:cause}), so
coverage should be interpreted together with the number of distinct lesions that produce it.
Because zoom strength also varied, a pre-specified matched control held the zoom factors, the number of zoomed samples and the padding fixed
(PraNet, \PmfSeeds{} seeds, \Bx) and changed only which lesions were zoomed out most. With the strongest zoom-out on the largest lesions
(coverage \PmfCovAnti\pct), small-lesion Dice was unchanged (\pt{\PmfAntiNone} points), whereas on random lesions
(\PmfCovRand\pct) or the smallest (\PmfCovPro\pct) it rose by \pt{\PmfRandNone} and
\pt{\PmfProNone}.

\subsection{Correcting coverage: held-out centres}\label{sec:res-xpvt}

\begin{figure}[tb]
\centering
\includegraphics[width=\textwidth]{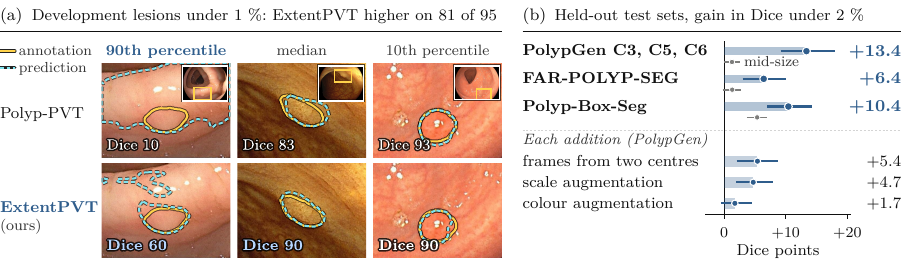}
\caption{\textbf{ExtentPVT outperforms Polyp-PVT across held-out datasets.} (a)~Development images (\Bx) at percentiles
of per-image gain (annotation yellow, prediction cyan). (b)~Held-out gains under 2\pct{} and PolypGen ablations
(95\pct{} intervals).}\label{fig:polypgen}
\end{figure}

\begin{table}[t]
\centering
\caption{ExtentPVT on the held-out PolypGen centres C3, C5 and C6 (five seeds): \XpvtHeldoutAllN{} frames with a lesion, \XpvtHeldoutBandN{} with lesions under 2\pct{} of the frame (in \XpvtHeldoutBandClusters{} clusters),
\XpvtHeldoutSmallN{} under 1\pct{} and \XpvtHeldoutMidN{} mid-size. $\dagger$: pre-specified primary comparison,
significant after Holm correction. The contribution of an addition is ExtentPVT minus ExtentPVT trained without it.
Scale augmentation alone is Polyp-PVT with it minus Polyp-PVT (descriptive). SAM2-UNet (post hoc) used three seeds. $\Delta$ before rounding.}\label{tab:polypgen}
\setlength{\tabcolsep}{3pt}
\begin{tabular}{@{}L{0.4612\textwidth}rr@{\hspace{10pt}}r@{\hspace{4pt}}l@{}}
\toprule
 & Polyp-PVT & \stackhead{ExtentPVT}{(ours)} & $\Delta$ & 95\pct{} CI \\
\midrule
Dice, lesions under 2\pct$^\dagger$ & \XpvtBandRZeroDice & \textbf{\XpvtBandFullDice} & \pt{\XpvtHOneDice} & \ci{\XpvtHOneDice} \\
Missed lesions under 2\pct{} (\%)$^\dagger$ & \XpvtBandRZeroMiss & \textbf{\XpvtBandFullMiss} & \pt{\XpvtHTwoMiss} & \ci{\XpvtHTwoMiss} \\
Dice, lesions under 1\pct & \XpvtMeanSmallRZeroDice & \textbf{\XpvtMeanSmallFullDice} & \pt{\XpvtSmallDice} & \ci{\XpvtSmallDice} \\
Dice, mid-size lesions & \XpvtMeanMidRZeroDice & \textbf{\XpvtMeanMidFullDice} & \pt{\XpvtMiddleDice} & \ci{\XpvtMiddleDice} \\
Dice, all lesions & \XpvtMeanAllRZeroDice & \textbf{\XpvtMeanAllFullDice} & \pt{\XpvtOverallDice} & \ci{\XpvtOverallDice} \\
\midrule
\multicolumn{5}{@{}l}{\emph{Contribution of each addition, Dice under 2\pct}} \\
Frames from two other centres & & & \pt{\XpvtAblNoAdded} & \ci{\XpvtAblNoAdded} \\
Scale augmentation & & & \pt{\XpvtAblNoSym} & \ci{\XpvtAblNoSym} \\
Colour augmentation & & & \pt{\XpvtAblNoAppear} & \ci{\XpvtAblNoAppear} \\
Scale augmentation alone, on Polyp-PVT & & & \pt{\XpvtScaleOnlyDice} & \ci{\XpvtScaleOnlyDice} \\
Everything beyond scale augmentation & & & \pt{\XpvtHThreeDice} & \ci{\XpvtHThreeDice} \\
\midrule
\multicolumn{5}{@{}l}{\emph{The same additions on a foundation-model architecture (post hoc), Dice under 2\pct}} \\
SAM2-UNet & \XpvtSamBandDice & \textbf{\XpvtXSamBandDice} & \pt{\XpvtHFiveDice} & \ci{\XpvtHFiveDice} \\
\bottomrule
\end{tabular}
\end{table}

ExtentPVT outperformed Polyp-PVT on small lesions at three PolypGen centres that no model in this study had seen,
with the model and analysis fixed before evaluation. For lesions under 2\pct{} of the frame,
Dice rose by \pt{\XpvtHOneDice} points, to \XpvtBandFullDice{}, and the miss rate fell from \XpvtBandRZeroMiss\pct{} to \XpvtBandFullMiss\pct{} (Table~\ref{tab:polypgen},
Fig.~\ref{fig:polypgen}b). All five seeds improved on both measures, and the gain was larger still on lesions under
1\pct{} (\pt{\XpvtSmallDice} points). Mid-size Dice rose by \pt{\XpvtMiddleDice} points, above its pre-specified safety limit of $-1.5$, and overall Dice rose from
\XpvtMeanAllRZeroDice{} to \XpvtMeanAllFullDice, while on the \Kv{} test images both models scored \MixIdDice{} (descriptive). On the \ThStillN{} \Bx{} images with a lesion under 2\pct{} (development), ExtentPVT outperformed Polyp-PVT across
decision thresholds and gained \pt{\BndGain} points on boundary F-score against \pt{\BndDiceGain} in
Dice (Appendix~\ref{app:late}).

Both sources of small lesions contributed. The frames from other centres added \pt{\XpvtAblNoAdded} points and scale
augmentation added \pt{\XpvtAblNoSym}, while colour augmentation added \pt{\XpvtAblNoAppear}.
With image and step counts fixed to separate size from data volume, leaving out the \PthreeDropN{} added frames with
lesions under 2\pct{} rather than as many mid-size ones changed \Bx{} Dice by \pt{\PthreeSmall} points under 2\pct{}
and \pt{\PthreeMid} at mid-size, and keeping a random third or two thirds restored \RpShareTwoThreeTenPt{} or
\RpShareFourSixTenPt\pct{} of the loss (pre-specified, development, Appendix~\ref{app:late}). Scale augmentation alone,
adding no images or steps, raised Polyp-PVT's Dice under 2\pct{} by \pt{\XpvtScaleOnlyDice} points (descriptive), about
half of ExtentPVT's gain, with mid-size Dice unchanged (\pt{\XpvtScaleOnlyMidDice}). ExtentPVT's gain held on \Bx{} at
the published training length (development, Appendix~\ref{app:published}), and the same additions on SAM2-UNet raised
held-out Dice under 2\pct{} by \pt{\XpvtHFiveDice} points (post hoc, Table~\ref{tab:polypgen}).

\textbf{Unrelated test sets.} In two further pre-specified tests on datasets unrelated to our training data, we audited
the masks before any model ran. On prospective FAR-POLYP-SEG~\cite{lalinia2026far}, with \FarPolypN{} polyp and
\FarNormalN{} normal frames from \FarPatN{} patients, the size audit found \FarShareLtOne\pct{} of lesions under 1\pct{}
and forecast a small-lesion drop. The forecast held, as Polyp-PVT scored \FarDropRZero{} points lower under 2\pct{}
than at mid-size. On these \FarSmallN{} lesions, ExtentPVT raised Dice from \FarSmallRZero{} to \FarSmallFull{}
(\pt{\FarSmallDice} points, in every seed), and under 1\pct{} by \pt{\FarLtOneDice}, with mid-size Dice non-inferior
(\pt{\FarMidDice}) and no more false-positive regions on normal frames from patients without or with polyps (ratios
\pt{\FarSafeA} and \pt{\FarSafeB}, Appendix~\ref{app:late}). A final pre-specified test on
Polyp-Box-Seg~\cite{chen2022polypboxseg}, across \PbsN{} images unused by our models, repeated the forecast and the gain
(\pt{\PbsXpvt} points under 2\pct), and met its primary endpoint with added frame and step counts fixed, as 138 video
frames with small box-labelled lesions outperformed 138 mid-size ones (\pt{\PbsKusKum} points under 2\pct,
Table~\ref{tab:pbs}).

\subsection{Correcting coverage: colonoscopy video}\label{sec:res-video}

\begin{table}[t]
\centering
\caption{Held-out REAL-Colon centres 001 and 004 (\RcVsRefCandPolyps{} histology-confirmed diminutive polyps, three
seeds, pre-specified). $\Delta$ against ExtentPVT, before rounding. $\dagger$: primary endpoint.}\label{tab:video}
\setlength{\tabcolsep}{2.4pt}
\begin{tabular}{@{}L{0.44\textwidth}rr@{\hspace{9pt}}r@{\hspace{3.6pt}}l@{}}
\toprule
 & ExtentPVT & \stackhead{ExtentPVT-V}{(ours)} & $\Delta$ & 95\pct{} CI \\
\midrule
Diminutive-polyp boxes detected (\%)$^\dagger$ & \RcVsRefCandPrimRef & \textbf{\RcVsRefCandPrimModel} & \pt{\RcVsRefCandPrim} & \ci{\RcVsRefCandPrim} \\
\quad centre 001 & & & \pt{\RcVsRefCandCohA} & \ci{\RcVsRefCandCohA} \\
\quad centre 004 & & & \pt{\RcVsRefCandCohB} & \ci{\RcVsRefCandCohB} \\
\quad trained with REAL-Colon only & & & \pt{\RcVsRefRowsPrim} & \ci{\RcVsRefRowsPrim} \\
\midrule
False-positive regions per frame & \RcVsRefCandFpRef & \textbf{\RcVsRefCandFpModel} & \pt{\RcVsRefCandFp} & \ci{\RcVsRefCandFp} \\
Boxes under 1\pct{} detected (\%) & \RcVsRefCandSmallRef & \textbf{\RcVsRefCandSmallModel} & \pt{\RcVsRefCandSmall} & \ci{\RcVsRefCandSmall} \\
\bottomrule
\end{tabular}
\end{table}

Trained with additional box-labelled video frames, ExtentPVT-V outperformed ExtentPVT at two held-out REAL-Colon
centres, detecting \RcVsRefCandPrimModel\pct{} against \RcVsRefCandPrimRef\pct{} of boxes of histology-confirmed
diminutive polyps in one pre-specified analysis. It also raised detection of boxes under 1\pct{} of the frame from \RcVsRefCandSmallRef\pct{} to
\RcVsRefCandSmallModel\pct{} (descriptive), and on polyp frames reduced false-positive regions by about a third, from
\RcVsRefCandFpRef{} to \RcVsRefCandFpModel{} per frame (Table~\ref{tab:video}). Consistent with the coverage gap, the gain
concentrated at centre 001, where small boxes are abundant (\ExRcMax\pct{} under 1\pct, Fig.~\ref{fig:atlas}, against
\ExRcMin\pct{} at centre 004, where detection was unchanged). In development video from REAL-Colon centres 002 and 003, detection odds rose
\SmOrExtMin- to \SmOrExtMax-fold per doubling of extent, for Polyp-PVT with and without scale augmentation and for
ExtentPVT, but did not rise with polyp size in millimetres (Polyp-PVT \SmOrMm{} per doubling, Appendix~\ref{app:late}).

\subsection{Size coverage and network architecture}\label{sec:res-arch}

In development, no network, test-time, resolution or loss-weighting change matched restoring small-lesion coverage.
With training data fixed, none of five alternative encoders or the decoder and test-time variants raised small-lesion
Dice on both \Bx{} and the external pool, and doubling video resolution did not raise small-box recall. Zoom-tile
fusion, PVTv2-b4 and PVTv2-b5 improved Dice on \Bx{} alone, and the rest gave no gain or a loss
(Appendix~\ref{app:arch}, Table~\ref{tab:arch}). Reweighting the loss towards small lesions, in a development test registered before any run, did
no better, changing \Bx{} Dice under 2\pct{} by \pt{\LwLossHalf} and \pt{\LwLossOne} points against \pt{\LwFrames} from
the PolypGen frames (Appendix~\ref{app:arch}). Even with DINOv2 ViT-L, a sixth encoder that improved both \Bx{} and
CVC-ColonDB (\pt{\VitEnc} and \pt{\VitEncColon} points under 2\pct), adding the PolypGen frames improved Dice by more
(\pt{\VitAdded} and \pt{\VitAddedColon}, Table~\ref{tab:vit}).

\FloatBarrier
\section{Discussion}\label{sec:discussion}

\textbf{Size coverage as a predictive determinant.} Cross-centre loss in polyp segmentation is commonly attributed to
appearance shift or network design, yet size coverage predicted the small-lesion drop and restoring coverage closed
nearly half of it without changing the network. First, coverage computed from labels and augmentation settings before
training tracked the gains of \RhoSmallN{} PraNet configurations at a held-out centre (Spearman \pt{\EtisEthreeFull})
and forecast the small-lesion drop on two unrelated sets before any model ran. Second, in development, the gain followed
which sizes were shown rather than repetition frequency or zoom strength (Sects.~\ref{sec:res-cause}
and~\ref{sec:res-dose}), and contrast, frame quality and position explained neither the drop nor ExtentPVT's gain
(development, post hoc, Appendix~\ref{app:robust}).

\textbf{The size audit as a procedure.} The first three steps need only the labels.
\begin{enumerate}
\item Compute training lesion extents (Eq.~\ref{eq:extent}) and post-augmentation coverage (Eq.~\ref{eq:coverage}).
\item Repeat on about 100 box-labelled target frames from many procedures (Appendix~\ref{app:examples}).
\item Compute the coverage gap for each size band (Eq.~\ref{eq:gap}). Expect failure in any band common at
the target but nearly absent from training (for \Kv, under 1\pct).
\item Close the gap with missing-size lesions, from other centres or rescaled views (Eq.~\ref{eq:scale}),
before changing the network. Report Dice and miss rate per band, as pooled Dice can conceal
the failure, the source of a gain and costs elsewhere. On CVC-ColonDB, lesions under 2\pct{} (\RfLtTwoShare\pct{} of frames)
gave \RfGainShareLtTwo\pct{} of Polyp-PVT's gain over PraNet (Appendix~\ref{app:published}).\end{enumerate}
The best correction varies by pipeline (Sect.~\ref{sec:res-cause}) and should be tested against repeating lesions
equally often. Where only box labels exist, an inscribed ellipse gave \PbsShareBxePt\pct{} of a mask's gain on
Polyp-Box-Seg (Appendix~\ref{app:late}), matching label-shape effects on localisation~\cite{osakabe2025sm}.

\textbf{Limitations.} ExtentPVT's added frames come from the same PolypGen release as three held-out centres and enlarge
the training set, although scale augmentation without added images, matched-count lesion-size controls and two unrelated
test sets isolate size coverage (Sect.~\ref{sec:res-xpvt}). On LDPolypVideo~\cite{ma2021ldpolypvideo}, ExtentPVT-V again
reduced false positives on annotated clips without retaining its box-detection gain over ExtentPVT, while ExtentPVT
raised first-frame detection and its additions nearly doubled small-box recall in Mask R-CNN
(Appendix~\ref{app:late}).

\textbf{Conclusion.} In polyp segmentation, lesion-size coverage from labels alone showed where cross-centre accuracy
would fall before any model ran. At held-out ETIS, lowering coverage deepened that loss and raising coverage reduced it.
ExtentPVT, which restores the missing sizes in training at no added inference cost, halved misses under 2\pct{} at three
held-out centres and improved Dice on two test sets unrelated to all training data, while its additions transferred to
other architectures. We recommend that a size audit and reporting by lesion size become routine in external validation
studies.

\FloatBarrier

\clearpage  %

\bibliography{references}

\appendix
\section{Implementation details}\label{app:impl}

\begin{table}[!htb]
\centering
\caption{Datasets and their roles. Each pre-specified analysis of a held-out test set was run once, after its plan had
been fixed.}\label{tab:data}
\setlength{\tabcolsep}{4pt}
\begin{tabular}{@{}L{0.25\textwidth}L{0.43\textwidth}L{0.22\textwidth}@{}}
\toprule
Set & Content & Use \\
\midrule
\Kv, \Bk & \MSKvTrainImgN{} and \MSBkTrainImgN{} training images, one centre each & training sources \\
\Bx & \MSBxN{} \Bk{} images, used to test \Kv-trained models & development test \\
External pool & CVC-ClinicDB, CVC-ColonDB, CVC-300 (\MSSharedN{} images), plus the \Kv{} test split for \Bk-trained models & development test \\
ETIS & 196 images, one unseen centre & held-out test \\
PolypGen C1, C2 & \XpvtAddedN{} frames with a lesion & ExtentPVT training and \Bk{} development test \\
PolypGen C3, C5, C6 & \XpvtHeldoutAllN{} frames with a lesion (\XpvtHeldoutBandN{} under 2\pct), three unseen centres & held-out test \\
REAL-Colon 002 and 003, KUMC & colonoscopy video frames with box labels & ExtentPVT-V training (002 and 003 also development video) \\
FAR-POLYP-SEG & \FarPolypN{} frames with a lesion, \FarNormalN{} normal frames, \FarPatN{} patients, one unrelated centre & held-out test \\
REAL-Colon 001, 004 & video from two unseen centres, \RcVsRefCandPolyps{} confirmed diminutive polyps & held-out test \\
Polyp-Box-Seg & \PbsN{} images after near-duplicate removal, unrelated to all training data & held-out test \\
LDPolypVideo & 60 test clips, \LdNAll{} boxes, one unrelated video source & held-out test \\
\bottomrule
\end{tabular}
\end{table}

\textbf{Data.} For \Kv{} and \Bk{} (NeoPolyp-Small), we used the public split of~\citet{koleilat2026medclipseg},
which assigns 800, 100 and 100 images of \Kv{} and 799, 100 and 100 images of \Bk{} to training, validation and
testing. \Bx{} comprises the \MSBxN{} training and validation images of \Bk{} and serves exclusively as a test set for
models trained on \Kv. The CVC images are the standard test sets of CVC-ClinicDB (\MSTestClinicDBN)~\cite{bernal2015wmdova},
CVC-ColonDB (\MSTestColonDBN)~\cite{bernal2012towards,tajbakhsh2016automated} and CVC-300
(\MSTestCVCN)~\cite{vazquez2017benchmark}. ETIS-LaribPolypDB~\cite{silva2014toward,bernal2017comparative} contains 196
images from a centre that contributes to none of the other datasets used here. From
PolypGen~\cite{ali2023multi,ali2024assessing}, we removed \XpvtExcludedN{} frames that duplicate an image in another
public polyp dataset. A rule fixed before any mask was inspected assigned the PolypGen centres their roles. C1 and C2
provide training frames, C3, C5 and C6 are held out, and the centre whose group also released \Kv{} is not used.
In every test set, the reference standard is the annotation released with the dataset, a mask for still images and
a box for video frames, with the size in millimetres and the histology of each REAL-Colon polyp taken from that
dataset's lesion records.
Within each test set, exact duplicates, near-duplicates and frames from the same sequence were grouped into clusters,
and the bootstrap resamples these clusters rather than individual images. Because \Bk{} images carry no sequence
information, we additionally joined, post hoc, the \Bx{} images whose DINOv2 embeddings were similar (cosine
similarity above 0.90, or above 0.88). The widths of four intervals on lesions under 2\pct{} changed by \BkSensLo{}
to \BkSensHi\pct, and no bound changed sign.

\textbf{Common training protocol.} Inputs were 224 pixels wide, or 352 pixels for the PVT-based models. Each batch was
presented at 0.75, 1 and 1.25 times the input size, and rotations within $\pm20^{\circ}$ were applied with probability
0.5. Because this multi-scale step resizes the whole frame, it leaves lesion extent unchanged. Training ran for 20 epochs
at a batch size of 16 with Adam (learning rate $10^{-4}$, cosine decay). Encoders were initialised from ImageNet
weights, and we evaluated the exponential moving average of the weights after the last epoch. On a single NVIDIA RTX~5000~Ada GPU, an ExtentPVT run took under half an hour. nnU-Net v2 ran its
default 2-D plan at native resolution for 1,000 epochs, and we evaluated its final checkpoint.

\textbf{Scale augmentation.} A factor $s$ is drawn uniformly from $[0.35, 1]$. Zoom-out shrinks the frame to $s$
times its side and pads it back to the original size with the channel mean, so that the extent is multiplied by
$s^{2}$, whereas zoom-in crops the central square of relative side $s$ and enlarges it back to the original size. Used on its
own, each is applied with probability 0.5. The random-direction form, which chooses one of the two with equal
probability, was applied to every sample in the PraNet comparison of Table~\ref{tab:cause} and to half of the samples
in ExtentPVT. On held-out ETIS, where \ExEtisLtOne\pct{} of masks cover less than 1\pct{} of the frame, zoom-out
outperformed zoom-in not only after \Kv{} training (Table~\ref{tab:cause}) but also for PraNet trained on \Bk{}
(\ExBkTrainLtOne\pct{} under 1\pct, still well below ETIS). The pre-specified test for a larger advantage after \Kv{}
training (\ExKvTrainLtOne\pct{} under 1\pct) gave \pt{\EtisEfourFullOne} points (\ci{\EtisEfourFullOne}, Holm
$p = \EtisEfourHolm$).

\textbf{Removal, restoration and repetition.} Removal deleted the \ExRemovedN{} \Bk{} training images whose lesion
covers less than 2\pct{} of the frame, and its control deleted \ExCtrlRemovedN{} images drawn at random from those
whose lesion covers 2 to 21\pct, so that the control kept every small lesion and every lesion above 21\pct. For the
nnU-Net restoration experiment, we paired each removed lesion with a retained image of the same rank in extent and
rescaled that image within a canvas of the original size, padded by replicating its edge pixels or with their median
colour, until its lesion matched the extent of the removed one. The control added the same retained images, unchanged,
the same number of times. Repetition showed each of the 25 \Kv{} training images with a lesion under 2\pct{} 13 times,
and its control showed as many random images with lesions of 2 to 21\pct{} equally often (PraNet, five seeds). On held-out ETIS (\EtisDSoneN{} small lesions), repetition again produced almost no change and stayed below the
pre-specified $+3$-point criterion (\pt{\EtisDSfourFullOne}, \ci{\EtisDSfourFullOne}), although with fewer lesions its
interval was wider than the $\pm3$-point result on \Bx{} in Table~\ref{tab:cause} (\DSfourN{} lesions, \pt{\DSfourFullOne} points).

\textbf{ExtentPVT.} ExtentPVT is trained under the common protocol with three additions. The first consists of
the \XpvtAddedN{} PolypGen frames from C1 and C2, added to the \Kv{} training set. The second is random-direction scale
augmentation, applied with probability 0.5. The third is colour augmentation, also applied with
probability 0.5, which scales brightness, contrast and saturation by factors in $[0.6, 1.4]$, shifts hue by up to
0.05 and applies gamma correction with an exponent in $[0.7, 1.5]$.

\textbf{ExtentPVT-V.} ExtentPVT-V extends the training set of ExtentPVT with 691 frames from REAL-Colon centres 002 and
003, about eight evenly spaced annotated frames per polyp, and 1,644 frames from KUMC, up to 24 per video with
preference given to boxes under 4\pct{} of the frame. Because these lesions are annotated only with a bounding box, we
ran ExtentPVT as a teacher, as in self-training on surgical video~\cite{nataraj2026phantomgate}, on a square region centred on each box and took its prediction within the box, enlarged by 10\pct, as the
training label, falling back to the ellipse inscribed in the box where that prediction covered less than 15\pct{} of the box or, for
KUMC (to exclude occasional box-filling predictions), more than 95\pct. A distillation loss towards the mean of
ExtentPVT and a copy of ExtentPVT trained with the REAL-Colon frames (also evaluated alone in Table~\ref{tab:video})
protects still-image accuracy, and a pre-specified rule selected the variant on the development video of REAL-Colon 002
and 003, subject to at most a 0.5-point Dice loss on the \MSSharedN{} CVC images. When box-annotated frames are scored, a predicted region that touches no box counts as a
false positive.

\section{Models used for each intervention}\label{app:grid}

PraNet is our main analysis model. nnU-Net serves as a second, self-configuring pipeline, with which we repeated the
removal experiment and tested restoration, and Polyp-PVT is the model against which ExtentPVT is compared.
Table~\ref{tab:grid} shows which model was used for each intervention, and a dash marks a combination that is not
reported here (apart from nnU-Net's ETIS comparison below).
We do not report nnU-Net's ETIS comparison of \Kv{} and \Bk{} training, because the two training sets differ in pixel
count and nnU-Net does not resample, so that this contrast confounds lesion size with pixel scale.

\textbf{Scale augmentation in nnU-Net.} Widening nnU-Net's undirected native-patch scaling did not improve the
\Kv-trained model (\pt{\NStwoFullOne} points on \Bx{}, \ci{\NStwoFullOne}, and \pt{\EtisNNScaleFullOne} on held-out
ETIS, \ci{\EtisNNScaleFullOne}, against the pre-specified $+3$-point criterion), whereas in the restoration test
(Table~\ref{tab:cause}) rescaling lesions on a padded canvas improved Dice by \pt{\RvEdgeUp} points at the training
pixel scale and \pt{\RRTwoFullOne} at native scale.

\begin{table}[!htb]
\centering
\caption{Where each model and intervention is reported.}\label{tab:grid}\bigskip
\setlength{\tabcolsep}{4pt}
\begin{tabular}{@{}L{0.25\textwidth}L{0.16\textwidth}L{0.17\textwidth}L{0.13\textwidth}L{0.205\textwidth}@{}}
\toprule
Intervention & PraNet & nnU-Net & Polyp-PVT & Other networks \\
\midrule
Small-lesion drop (no intervention) & Table~\ref{tab:drop} & Table~\ref{tab:drop} & Table~\ref{tab:drop} & U-Nets and DINOv2 (Table~\ref{tab:drop}) \\
Removal of small lesions & Table~\ref{tab:cause} & Table~\ref{tab:cause} & Table~\ref{tab:cause} & -- \\
Restoration by rescaling & -- & Table~\ref{tab:cause} & -- & -- \\
Scale augmentation & Table~\ref{tab:cause}, Fig.~\ref{fig:dose} & text above & Table~\ref{tab:polypgen} & -- \\
Repeating existing small lesions & Table~\ref{tab:cause} & as control, Table~\ref{tab:cause} & -- & -- \\
Frames from other centres & -- & -- & Table~\ref{tab:polypgen} & SAM2-UNet (Table~\ref{tab:polypgen}), DINOv2 (Table~\ref{tab:vit}) \\
\bottomrule
\end{tabular}
\end{table}

\section{Architecture comparisons}\label{app:arch}

Table~\ref{tab:arch} lists the development comparisons discussed in Sect.~\ref{sec:res-arch}, each with three seeds.
Zoom-tile fusion predicts on enlarged tiles of the frame at test time and merges these predictions with the prediction
for the full frame, and the lesion-centre heatmap branch adds an output that marks the centres of lesions. Besides PVTv2-b5, we tried four other encoders, namely PVTv2-b4, ConvNeXt-B, SAM~2 Hiera-L and DINOv2-B. Of the \ArchRowsN{} changes in Table~\ref{tab:arch}, only the addition of PolypGen frames raised small-lesion Dice on
both test sets with intervals above zero (and the added video frames were the only other row with positive point estimates on both). A higher input resolution did not
change this finding. On REAL-Colon development frames, doubling the input side from 352 to 704 pixels changed
small-box recall by between \ResDiffMin{} and \ResDiffMax{} points.

\begin{table}[!htb]
\centering
\caption{Development comparisons. Change in Dice for lesions under 1\pct{} of the frame relative to the stated
starting point, with 95\pct{} bootstrap confidence intervals, on \Bx{} and on the external pool (the \MSSharedN{} CVC images). Each row
uses three seeds, and the ExtentPVT-V rows use an earlier development variant with twice the final distillation weight.}\label{tab:arch}
\setlength{\tabcolsep}{4pt}
\begin{tabular}{@{}L{0.28\textwidth}L{0.22\textwidth}ll@{}}
\toprule
Change & Starting point & \Bx & CVC \\
\midrule
PolypGen frames and colour augmentation & Polyp-PVT + scale & \ScrBaseAdded & \ScrPAdded \\
Colour augmentation only & Polyp-PVT + scale & \ScrBaseAppear & \ScrPAppear \\
Zoom-tile fusion & Polyp-PVT + scale & \ScrBaseZoom & \ScrPZoom \\
PVTv2-b5 encoder & Polyp-PVT + scale & \ScrBaseBFive & \ScrPBFive \\
SAM 2 Hiera-L encoder & Polyp-PVT + scale & \AsSam & \AsPSam \\
PVTv2-b4 encoder & Polyp-PVT + scale & \AsBFour & \AsPBFour \\
ConvNeXt-B encoder & Polyp-PVT + scale & \AsCnx & \AsPCnx \\
DINOv2-B encoder & Polyp-PVT + scale & \AsDinoB & \AsPDinoB \\
Feature pyramid network (FPN) decoder & Polyp-PVT + scale & \AsFpn & \AsPFpn \\
Video frames & ExtentPVT & \ScrKdFour & \ScrPKdFour \\
Zoom-tile fusion & ExtentPVT & \AsZThree & \AsPZThree \\
PVTv2-b5 encoder & ExtentPVT & \AsBFiveX & \AsPBFiveX \\
Lesion-centre heatmap branch & ExtentPVT & \AsOgg & \AsPOgg \\
Zoom-tile fusion & ExtentPVT-V & \ScrZfOne & \ScrPZfOne \\
Stride-4 output head & ExtentPVT-V & \ScrHrOne & \ScrPHrOne \\
\bottomrule
\end{tabular}
\end{table}

We also repeated the added-frames and encoder comparisons with a foundation-model encoder, DINOv2
ViT-L~\cite{oquab2024dinov2} with low-rank adapters (LoRA)~\cite{hu2022lora} (Table~\ref{tab:vit}). The PolypGen
frames raised its Dice on lesions under 2\pct{} by \pt{\VitAdded} points on \Bx{} and by \pt{\VitAddedColon} on
CVC-ColonDB. With the training data of ExtentPVT held fixed, the encoder itself added \pt{\VitEnc} and
\pt{\VitEncColon} points. It was the only change to the network that improved Dice on both of its test sets (\Bx{} and CVC-ColonDB, under 2\pct), yet it improved Dice less than
the frames did.

\begin{table}[!htb]
\centering
\caption{Foundation-model encoder (development). DINOv2 ViT-L/14 with LoRA of rank 16 on the
attention and projection layers and a light decoder, 448-pixel inputs, ExtentPVT's training loop with scale and colour
augmentation. Change in Dice on lesions under 2\pct{} of the frame against the stated starting point. CVC-ColonDB has \VitAddedColonClu{} clusters of small lesions. Intervals
resample clusters, then seeds.}\label{tab:vit}
\setlength{\tabcolsep}{4pt}
\begin{tabular}{@{}L{0.18\textwidth}L{0.27\textwidth}llr@{}}
\toprule
Change & Starting point & \Bx & CVC-ColonDB & Seeds \\
\midrule
PolypGen frames & DINOv2 ViT-L on \Kv & \VitAdded & \VitAddedColon & \VitAddedSeeds \\
DINOv2 ViT-L encoder & ExtentPVT, 448 pixels & \VitEnc & \VitEncColon & \VitEncSeeds \\
\bottomrule
\end{tabular}
\end{table}

Nor did reweighting the loss towards small lesions substitute for the added frames. In a development test registered
before any run (Polyp-PVT trained on \Kv{} with ExtentPVT's augmentation, five seeds), we weighted each lesion, together with a
15-pixel ring around it, by the ratio of a tenth of the frame area to the lesion area, raised to the power $\alpha$ and
floored at 1, so that with $\alpha = 1$ a lesion covering 0.2\pct{} of the frame counts fifty times. This changed Dice on
\Bx{} lesions under 2\pct{} by \pt{\LwLossHalf} points with $\alpha = 0.5$ (\ci{\LwLossHalf}) and by \pt{\LwLossOne}
with $\alpha = 1$, which also lowered large-lesion Dice (\pt{\LwLossOneLarge}, \ci{\LwLossOneLarge}), whereas the
PolypGen frames of ExtentPVT, added under the same training script, raised Dice under 2\pct{} by \pt{\LwFrames} (\ci{\LwFrames}). The
frames outperformed either weighting directly, by \pt{\LwDirHalf} and \pt{\LwDirOne} points on \Bx{}
(\ci{\LwDirHalf} and \ci{\LwDirOne}) and by \pt{\LwDirHalfCol} and \pt{\LwDirOneCol} on CVC-ColonDB.

\FloatBarrier
\section{Further held-out and development tests}\label{app:late}

\textbf{FAR-POLYP-SEG.} The test was specified, together with its models, checkpoint hashes, endpoints and success
criteria, before the dataset was downloaded. The archive matched its published checksum, and a pass over the labels
alone reproduced the publisher's totals (\FarPatN{} patients, \FarPolypN{} polyp frames and \FarNormalN{} normal
frames) before the forecast of the size audit was written and before any model was run. Masks were binarised at grey
levels above 127 and their components labelled with 4-connectivity, as in the publisher's code, and a normal frame
raises an alarm when its largest predicted component has at least 100 pixels. Intervals resample patients and frames within patients, with seeds paired (10,000 draws). Because neither model was trained on polyp-free frames, a 100-pixel threshold marks most normal frames for both segmenters, whereas ExtentPVT nearly halved
predicted foreground on normal frames (\FarFgFullA{} and \FarFgFullB\pct{} against \FarFgRZeroA{} and \FarFgRZeroB\pct)
and lowered 2,000-pixel alarms in cohort A from \FarSweepRZeroATwoThousand{} to \FarSweepFullATwoThousand\pct{}
(Table~\ref{tab:far}).

\textbf{Polyp-Box-Seg.} We ran one further pre-specified test, once, on Polyp-Box-Seg~\citep{chen2022polypboxseg}, which has \PbsNAll{} colonoscopy images with expert masks, one polyp per
image, none of them used by our models. Models (by checkpoint hash), endpoints, a minimum
number of small lesions and the forecast of the size audit, computed from the masks alone, were specified before the
download, and a pre-specified perceptual-hash screen excluded \PbsExcl{} images within a small difference-hash distance
of a training or development image before inference (none was a pixel-level copy). Of the remaining \PbsN{} images, \PbsLtTwoN{} hold a lesion
under 2\pct{} of the frame, and intervals resample images and seeds (10,000 draws). The forecast held, as Polyp-PVT scored
\PbsDropPvt{} points lower on these lesions than on mid-size ones, against a forecast of at least 10. ExtentPVT raised
their Dice from \PbsPvtLtTwo{} to \PbsXpvtLtTwo{} (\pt{\PbsXpvt} points under 2\pct, \pt{\PbsXpvtLtOne} under 1\pct{}
and \pt{\PbsXpvtAll} across all \PbsN{} images, in all \PbsSeedsXpvt{} seeds) and
reduced the share missed from \PbsMissPvt{} to \PbsMissXpvt\pct. The primary endpoint concerned box-annotated video frames
(described below). Added to the \PthreeDropN{} small-lesion PolypGen frames, 138 small-lesion KUMC frames labelled with
box ellipses outperformed 138 mid-size ones by \pt{\PbsKusKum} points on lesions under 2\pct{} (all
\PbsSeedsKus{} seeds), while at mid-size the mid-size frames improved Dice slightly more, so that each type of frame improved Dice at the
lesion sizes it contained. Box ellipses on the \PthreeDropN{} PolypGen frames themselves raised Dice by \pt{\PbsBxe} points,
\PbsShareBxePt\pct{} of the gain of their masks (\ci{\PbsShareBxe}), and the KUMC frames did not lower
Dice on large lesions against none added (\pt{\PbsKusBaseLarge} and \pt{\PbsKumBaseLarge} points, Table~\ref{tab:pbs}).
Table~\ref{tab:pbs} lists every contrast in every size band. We used the dataset for evaluation only and show none
of its frames.

\begin{table}[!htb]
\centering
\caption{Every pre-specified endpoint on FAR-POLYP-SEG, with five seeds per model. A lesion counts as missed when its
Dice is below 10. A false-positive region is a predicted component of at least 100 pixels on a normal frame. Cohort A
holds the normal frames of patients with no polyp frame, and cohort B those of patients with one. The success criteria
were an interval above 0 for the primary endpoint, a lower bound above $-2$ for mid-size Dice, and an upper bound
below 1.25 for the false-positive ratio in both cohorts. Bold marks the values where ExtentPVT is better.}\label{tab:far}
\setlength{\tabcolsep}{3pt}
\begin{tabular}{@{}L{0.27\textwidth}L{0.095\textwidth}L{0.16\textwidth}L{0.16\textwidth}L{0.245\textwidth}@{}}
\toprule
Endpoint & Frames, patients & Polyp-PVT & ExtentPVT & Difference (95\pct{} CI) \\
\midrule
Dice, lesions under 2\pct{} (primary) & \FarNSmall, \FarPSmall & \FarMSmallRZeroDice & \textbf{\FarMSmallFullDice} & \FarSmallDice \\
Dice, lesions under 1\pct & \FarNLtOne, \FarPLtOne & \FarMLtOneRZeroDice & \textbf{\FarMLtOneFullDice} & \FarLtOneDice \\
Dice, mid-size lesions & \FarNMid, \FarPMid & \FarMMidRZeroDice & \textbf{\FarMMidFullDice} & \FarMidDice \\
Dice, all lesions & \FarNAll, \FarPAll & \FarMAllRZeroDice & \textbf{\FarMAllFullDice} & \FarAllDice \\
Missed (\%), under 2\pct & & \FarMSmallRZeroMiss & \textbf{\FarMSmallFullMiss} & \FarSmallMiss \\
Missed (\%), under 1\pct & & \FarMLtOneRZeroMiss & \textbf{\FarMLtOneFullMiss} & \FarLtOneMiss \\
Missed (\%), mid-size & & \FarMMidRZeroMiss & \FarMMidFullMiss & \FarMidMiss \\
Missed (\%), all lesions & & \FarMAllRZeroMiss & \FarMAllFullMiss & \FarAllMiss \\
\midrule
False-positive regions per frame, A & \FarFramesA, \FarPatsA & \FarCompRZeroA & \textbf{\FarCompFullA} & ratio \FarSafeA \\
False-positive regions per frame, B & \FarFramesB, \FarPatsB & \FarCompRZeroB & \textbf{\FarCompFullB} & ratio \FarSafeB \\
Frames with an alarm (\%), A & & \FarAlarmRZeroOneA & \textbf{\FarAlarmFullOneA} & \FarAlarmDiffA \\
Frames with an alarm (\%), B & & \FarAlarmRZeroOneB & \textbf{\FarAlarmFullOneB} & \FarAlarmDiffB \\
Regions $\geq0.5\pct$ of the frame, per frame, A / B & & \FarLargeRZeroA{} / \FarLargeRZeroB & \textbf{\FarLargeFullA} / \textbf{\FarLargeFullB} & \\
Predicted foreground (\% of frame), A / B & & \FarFgRZeroA{} / \FarFgRZeroB & \textbf{\FarFgFullA} / \textbf{\FarFgFullB} & \\
Patients with an alarm (\%), A / B & & \FarPatAlarmRZeroA{} / \FarPatAlarmRZeroB & \FarPatAlarmFullA{} / \FarPatAlarmFullB & \\
Alarm (\%), A, gate 1 / 500 / 1,000 / 2,000 px & & \FarSweepRZeroAOne{} / \FarSweepRZeroAFiveHundred{} / \FarSweepRZeroAThousand{} / \FarSweepRZeroATwoThousand & \FarSweepFullAOne{} / \textbf{\FarSweepFullAFiveHundred} / \textbf{\FarSweepFullAThousand} / \textbf{\FarSweepFullATwoThousand} & \\
\bottomrule
\end{tabular}
\end{table}

\begin{table}[!htb]
\centering
\caption{Every contrast by lesion size on Polyp-Box-Seg, a test set none of our models had used (pre-specified, run
once on \PbsN{} images), as the Dice difference with its 95\pct{} interval over images and seeds (10,000 draws). P1 was
the primary endpoint, S1 and S2 were secondary, and the other rows are descriptive. The KUMC rows add 138 video frames
with box-ellipse labels beside the \PthreeDropN{} PolypGen small-lesion frames, in place of 138 other PolypGen frames,
and none added means no KUMC frames. In P1 and the two none-added rows, every variant trains on 428 PolypGen and KUMC
frames. The box-ellipse and mask rows compare the \PthreeDropN{} PolypGen frames with either label against leaving them
out.}\label{tab:pbs}
\setlength{\tabcolsep}{2pt}
\begin{tabular}{@{}L{0.22\textwidth}ccccc@{}}
\toprule
Contrast & \stackc{under 1\pct}{(\PbsLtOneN)} & \stackc{under 2\pct}{(\PbsLtTwoN)} & \stackc{mid-size}{(\PbsMidN)} & \stackc{large}{(\PbsLargeN)} & \stackc{all}{(\PbsN)} \\
\midrule
P1: KUMC small $-$ mid-size & \stackc{\pt{\PbsKusKumLtOne}}{\ci{\PbsKusKumLtOne}} & \stackc{\pt{\PbsKusKum}}{\ci{\PbsKusKum}} & \stackc{\pt{\PbsKusKumMid}}{\ci{\PbsKusKumMid}} & \stackc{\pt{\PbsKusKumLarge}}{\ci{\PbsKusKumLarge}} & \stackc{\pt{\PbsKusKumAll}}{\ci{\PbsKusKumAll}} \\[2pt]
S1: ExtentPVT $-$ Polyp-PVT & \stackc{\pt{\PbsXpvtLtOne}}{\ci{\PbsXpvtLtOne}} & \stackc{\pt{\PbsXpvt}}{\ci{\PbsXpvt}} & \stackc{\pt{\PbsXpvtMid}}{\ci{\PbsXpvtMid}} & \stackc{\pt{\PbsXpvtLarge}}{\ci{\PbsXpvtLarge}} & \stackc{\pt{\PbsXpvtAll}}{\ci{\PbsXpvtAll}} \\[2pt]
S2: box ellipses $-$ none & \stackc{\pt{\PbsBxeLtOne}}{\ci{\PbsBxeLtOne}} & \stackc{\pt{\PbsBxe}}{\ci{\PbsBxe}} & \stackc{\pt{\PbsBxeMid}}{\ci{\PbsBxeMid}} & \stackc{\pt{\PbsBxeLarge}}{\ci{\PbsBxeLarge}} & \stackc{\pt{\PbsBxeAll}}{\ci{\PbsBxeAll}} \\[2pt]
masks $-$ none & \stackc{\pt{\PbsMaskLtOne}}{\ci{\PbsMaskLtOne}} & \stackc{\pt{\PbsMask}}{\ci{\PbsMask}} & \stackc{\pt{\PbsMaskMid}}{\ci{\PbsMaskMid}} & \stackc{\pt{\PbsMaskLarge}}{\ci{\PbsMaskLarge}} & \stackc{\pt{\PbsMaskAll}}{\ci{\PbsMaskAll}} \\[2pt]
KUMC small $-$ none added & \stackc{\pt{\PbsKusBaseLtOne}}{\ci{\PbsKusBaseLtOne}} & \stackc{\pt{\PbsKusBase}}{\ci{\PbsKusBase}} & \stackc{\pt{\PbsKusBaseMid}}{\ci{\PbsKusBaseMid}} & \stackc{\pt{\PbsKusBaseLarge}}{\ci{\PbsKusBaseLarge}} & \stackc{\pt{\PbsKusBaseAll}}{\ci{\PbsKusBaseAll}} \\[2pt]
KUMC mid-size $-$ none added & \stackc{\pt{\PbsKumBaseLtOne}}{\ci{\PbsKumBaseLtOne}} & \stackc{\pt{\PbsKumBase}}{\ci{\PbsKumBase}} & \stackc{\pt{\PbsKumBaseMid}}{\ci{\PbsKumBaseMid}} & \stackc{\pt{\PbsKumBaseLarge}}{\ci{\PbsKumBaseLarge}} & \stackc{\pt{\PbsKumBaseAll}}{\ci{\PbsKumBaseAll}} \\[2pt]
\bottomrule
\end{tabular}
\end{table}

\textbf{Development tests.} We also pre-specified further development tests, each registered with
its training variants, endpoints and expected results before any of its comparisons could be computed.
Table~\ref{tab:latedev} adds the mid-size results of the matched zoom control of Sect.~\ref{sec:res-dose}.
Each test of added PolypGen frames trains ExtentPVT with 428 of its 497, namely 359 shared by every variant and
\PthreeDropN{} more, which differ only in how many contain a lesion under 2\pct{} of the frame rather than a mid-size one
and in how these lesions are labelled, so that every difference arises from what the frames show rather than from the
amount of data (ten seeds unless stated otherwise).

\begin{table}[!htb]
\centering
\caption{Matched zoom control (PraNet, \PmfSeeds{} seeds), with 95\pct{} intervals over image clusters and seeds. All
variants use the same zoom factors and padding and give the strongest zoom-out to the largest lesions, to random
lesions or to the smallest.}\label{tab:latedev}
\setlength{\tabcolsep}{3pt}
\begin{tabular}{@{}L{0.34\textwidth}L{0.23\textwidth}L{0.37\textwidth}@{}}
\toprule
Comparison & Test set, band & Difference (95\pct{} CI) \\
\midrule
Random $-$ largest (primary),\newline smallest $-$ random & \Bx, under 1\pct & \PmfRandAnti\newline \PmfProRand \\
Largest, random, smallest\newline (each $-$ no zoom) & \Bx, mid-size & \PmfAntiNoneMid\newline \PmfRandNoneMid\newline \PmfProNoneMid \\
\bottomrule
\end{tabular}
\end{table}

\textbf{Number, novelty and labelling of the added lesions.} Kept in place of as many mid-size frames, 23 or 46 of
the \PthreeDropN{} small-lesion frames, drawn afresh for each seed, restored \RpShareTwoThreeTenPt{} or
\RpShareFourSixTenPt\pct{} of the loss from leaving all \PthreeDropN{} out (ten seeds), close to the share of frames
kept, so the gain grew in proportion to the number of frames. The \PthreeDropN{} distinct frames outperformed 23
frames shown three times each, which match them in small-lesion samples and in coverage (\OscLo{} to \OscHi{} against
\ShcSixNine\pct{} under 2\pct{} after augmentation), by \pt{\RpOsDistinctTen} points on \Bx{} lesions under 2\pct{} (\ci{\RpOsDistinctTen}), so distinct lesions
contributed more than repeated ones, as in Table~\ref{tab:cause}. Labelled with the ellipse inscribed in each box, the
frames recovered \BlShareEllPt\pct{} of the gain of their masks (\ci{\BlShareEll}), although masks remained more
valuable (\pt{\BlMaskEll} points, \ci{\BlMaskEll}), as the shape of a training label also changes localisation accuracy~\cite{osakabe2025sm}. Filling each box instead recovered only \BrShareRectPt\pct, because a
filled box enlarges its lesion. Of the \PthreeDropN{} filled boxes, \BrRectOut{} covered 2\pct{} of the frame or more,
against \BrEllOut{} ellipses and no masks, whereas the box shrunk to the area of its ellipse recovered
\BsShareSboxPt\pct{} and did not differ from the ellipse (\pt{\BsEllSbox} points). The filled box thus
lost its value by moving the added lesions out of the small band, as the size audit predicts. Beyond the PolypGen
frames, 138 small-lesion frames from KUMC video, labelled by box ellipses, outperformed as many mid-size frames from
the same \DkVideos{} videos by \pt{\DkSmMidHi} points on \Bx{} lesions under 2\pct{} (\ci{\DkSmMidHi}, and \pt{\DkSmMidHiLtOne}
under 1\pct), so the gain had not levelled off. They left mid-size Dice unchanged (\pt{\DkSmMidHiMid}) and
showed the same pattern on CVC-ColonDB within a wider interval (\pt{\DkSmMidHiCol}, \ci{\DkSmMidHiCol}).

\textbf{Removal in Polyp-PVT.} The removal test on Polyp-PVT in Table~\ref{tab:cause} scored frames of PolypGen C1 and
C2. Because the frames of C2 come from video, neighbouring frame numbers can show the same polyp, whereas the
pre-specified intervals grouped only near-identical frames. Grouping, post hoc, the C1 frames by case and the C2 frames
whose numbers differ by at most 10 (\PfourSensClu{} clusters for the \PfourSmallN{} lesions under 2\pct) gave
\PfourSensSmall{} instead of \PfourSmall, so the result does not depend on this grouping.

\textbf{Size on screen rather than in millimetres.} Extent depends on the distance of a polyp from the camera as well
as on its size. In the full labels of REAL-Colon centres 002 and 003, every one of the \AePolyps{} polyps covered less
than 1\pct{} of the frame in some frames, and \AeBoxTwoMin{} to \AeBoxTwoMax\pct{} of all boxes covered less than 2\pct.
On the development video of these centres (\SmBoxes{} boxes of \SmPolyps{} polyps with a recorded size, five seeds), we
related detection to both quantities with a logistic regression on log extent and log size, planned before the tables
were built, with intervals that resample polyps. In Polyp-PVT, Polyp-PVT with scale augmentation and ExtentPVT alike,
the odds of detection rose with extent, by a factor of \SmOrExtMin{} to \SmOrExtMax{} per doubling (Polyp-PVT
\SmOrExt), but not with size in millimetres (Polyp-PVT \SmOrMm), and detection rose from \SmRateLo\pct{} of boxes under
0.5\pct{} of the frame to \SmRateHi\pct{} of those above 5\pct. Post hoc, the odds ratio for extent exceeded that for size by a factor of \SmOrRatio{}
(Polyp-PVT). Within single polyps (post hoc), Polyp-PVT detected the
same polyp of 1 to 5\,mm in \SmFar\pct{} of the frames in which its box covered less than 1\pct{} of the frame and in
\SmClose\pct{} of those in which it covered more than 2\pct{} (\pt{\SmWithin} points, \ci{\SmWithin}, and \SmBetterClose{}
of \SmWithinN{} polyps were detected more often close up). For the network, the same diminutive polyp is small when it is far from the camera and larger when it is
close, which is why we measure coverage in extent.

\textbf{LDPolypVideo, a third video source.} We repeated the video comparisons once on
LDPolypVideo~\citep{ma2021ldpolypvideo}, colonoscopy clips recorded in China and unrelated to all of our training
data. Models, seeds, endpoints and expected results were fixed on its 100 development clips before the 60 test clips
(\LdNAll{} boxes, \LdNSmall{} of them under 1\pct{} of the frame, in \LdClipsSmall{} clips) were scored once. A box
counts as detected when the prediction covers at least 10\pct{} of it, and Table~\ref{tab:ldpv} lists every endpoint.
ExtentPVT detected more boxes under 1\pct{} than Polyp-PVT in all five seeds (\LdXpvtSmall\pct{} against
\LdPvtSmall\pct, \pt{\LdASmall} points, falling short of the pre-specified criterion across the \LdClipsSmall{} clips),
detected more polyps on their first frame (\LdOnFirstXpvt\pct{} against \LdOnFirstPvt\pct, \pt{\LdOnAFirst} points),
marked fewer false-positive regions (\pt{\LdAFp}) and exceeded Polyp-PVT with scale augmentation alone by
\pt{\LdOverScaleSmall} points under 1\pct. Applying ExtentPVT's training additions to Mask R-CNN nearly doubled its
detection under 1\pct{} (\LdRcnnxSmall\pct{} against \LdRcnnSmall\pct, \pt{\LdDetGainSmall} points).

\begin{table}[!htb]
\centering
\caption{Every endpoint on the LDPolypVideo test clips. Polyp-PVT and ExtentPVT have five seeds and ExtentPVT-V has
three, paired with ExtentPVT's seeds 1 to 3, so its differences need not equal those of the column means. The success
criteria were an interval above 0 on boxes under 1\pct{} for ExtentPVT $-$ Polyp-PVT, and a lower bound above $-5$
there, with fewer false-positive regions, for ExtentPVT-V $-$ ExtentPVT. Intervals resample clips, then seeds
(4,000 draws). A first frame is the frame in which a polyp comes into view after at least five frames without a box
(defined after the development clips were scored). The polyp-free videos used three seeds per model and every fifth
frame. Bold marks a row's best value where it belongs to one of our models.}\label{tab:ldpv}
\setlength{\tabcolsep}{3pt}
\begin{tabular}{@{}L{0.2\textwidth}ccccc@{}}
\toprule
Endpoint & Polyp-PVT & ExtentPVT & ExtentPVT-V & \stackc{ExtentPVT}{$-$ Polyp-PVT} & \stackc{ExtentPVT-V}{$-$ ExtentPVT} \\
\midrule
Boxes detected (\%), under 1\pct{} (\LdNSmall) & \LdPvtSmall & \textbf{\LdXpvtSmall} & \LdVidSmall & \stackc{\pt{\LdASmall}}{\ci{\LdASmall}} & \stackc{\pt{\LdBSmall}}{\ci{\LdBSmall}} \\[2pt]
\quad under 2\pct{} (\LdNTwo) & \LdPvtTwo & \textbf{\LdXpvtTwo} & \LdVidTwo & \stackc{\pt{\LdATwo}}{\ci{\LdATwo}} & \stackc{\pt{\LdBTwo}}{\ci{\LdBTwo}} \\[2pt]
\quad mid-size (\LdNMid) & \LdPvtMid & \LdXpvtMid & \LdVidMid & \stackc{\pt{\LdAMid}}{\ci{\LdAMid}} & \stackc{\pt{\LdBMid}}{\ci{\LdBMid}} \\[2pt]
\quad all (\LdNAll) & \LdPvtAll & \textbf{\LdXpvtAll} & \LdVidAll & \stackc{\pt{\LdAAll}}{\ci{\LdAAll}} & \stackc{\pt{\LdBAll}}{\ci{\LdBAll}} \\[2pt]
False-positive regions per frame & \LdFpPvt & \LdFpXpvt & \textbf{\LdFpVid} & \stackc{\pt{\LdAFp}}{\ci{\LdAFp}} & \stackc{\pt{\LdBFp}}{\ci{\LdBFp}} \\[2pt]
Polyps detected on their first frame (\%, \LdOnN) & \LdOnFirstPvt & \LdOnFirstXpvt & \textbf{\LdOnFirstVid} & \stackc{\pt{\LdOnAFirst}}{\ci{\LdOnAFirst}} & \stackc{\pt{\LdOnBFirst}}{\ci{\LdOnBFirst}} \\[2pt]
Frames to first detection, capped at 25 & & & & \stackc{\pt{\LdOnADelay}}{\ci{\LdOnADelay}} & \stackc{\pt{\LdOnBDelay}}{\ci{\LdOnBDelay}} \\[2pt]
\midrule
\multicolumn{6}{@{}l@{}}{\emph{Boxes under 1\pct{} detected, other pre-specified comparisons}} \\
\multicolumn{6}{@{}>{\raggedright\arraybackslash}p{0.97\textwidth}@{}}{Scale augmentation alone $-$ Polyp-PVT: \LdScaleOnlySmall{} (five seeds)} \\
\multicolumn{6}{@{}>{\raggedright\arraybackslash}p{0.97\textwidth}@{}}{ExtentPVT $-$ scale augmentation alone: \LdOverScaleSmall{} (five seeds)} \\
\multicolumn{6}{@{}>{\raggedright\arraybackslash}p{0.97\textwidth}@{}}{Mask R-CNN trained as ExtentPVT $-$ Mask R-CNN: \LdDetGainSmall{} (three seeds, \LdRcnnxSmall{} against \LdRcnnSmall\pct)} \\
\midrule
\multicolumn{6}{@{}l@{}}{\emph{Polyp-free videos (\LdPfFrames{} frames), with ratios in the last two columns}} \\
False-positive regions per frame & \LdPfFpPvt & \LdPfFpXpvt & \LdPfFpVid & \stackc{\pt{\LdPfARatio}}{\ci{\LdPfARatio}} & \stackc{\pt{\LdPfBRatio}}{\ci{\LdPfBRatio}} \\[2pt]
\quad alarms of $\geq$3 frames per minute & \LdPfPersPvt & \LdPfPersXpvt & \LdPfPersVid & \stackc{\pt{\LdPfAPersRatio}}{\ci{\LdPfAPersRatio}} & \stackc{\pt{\LdPfBPersRatio}}{\ci{\LdPfBPersRatio}} \\[2pt]
\bottomrule
\end{tabular}
\end{table}

On the test clips, ExtentPVT-V reduced false-positive regions from \LdFpXpvt{} to \LdFpVid{} per frame, reached
\LdOnFirstVid\pct{} first-frame detection and shortened first-detection delay (\pt{\LdOnBDelay} frames), without
detecting more small boxes overall than ExtentPVT (\pt{\LdBSmall} points, with a lower bound below the pre-specified
$-5$-point margin). On the \LdPfN{} polyp-free colonoscopies (\LdPfMin{} min, recorded on other equipment), none of the
three segmenters was trained on polyp-free frames (\LdVTrainEmpty{} of ExtentPVT-V's \LdVTrainFrames{} training frames),
so false-positive regions per frame were unchanged (ratios \pt{\LdPfARatio} and \pt{\LdPfBRatio}), and the reduction of
about a third at REAL-Colon applies to frames with a polyp in view. In Mask R-CNN, which trains on negative background
proposals, the ExtentPVT additions lowered false-positive regions on polyp-free videos from \LdPfFpRcnn{} to
\LdPfFpRcnnx{} per frame (ratio \LdPfDetRatio) and left three-frame alarms per minute unchanged (\LdPfPersRcnnx{} against
\LdPfPersRcnn, ratio \LdPfDetPersRatio).

\textbf{Threshold and boundary measure.} On the LDPolypVideo development clips, ExtentPVT's higher recall on small boxes does not
stem from a lower effective threshold. On these clips
(three seeds per model, expected results fixed before scoring), ExtentPVT at a threshold of 0.99 still detected more
boxes under 1\pct{} than Polyp-PVT at 0.3 (\LdThrXpvtSmallStrict{} against \LdThrPvtSmallLenient\pct), with fewer
false-positive regions per frame. With Polyp-PVT's threshold raised until it marked as many false-positive regions
as ExtentPVT, the gain grew from \LdThrHalfGain{} to \pt{\LdThrGain} points (\ci{\LdThrGain}).
Still images behave in the same way. On the \ThStillN{} \Bx{} images with a lesion under 2\pct{} of the frame
(development, five seeds per model, expected results fixed before scoring), ExtentPVT at a threshold of 0.9
exceeded Polyp-PVT at its most favourable threshold, which was also \ThStillTstar, by \pt{\ThStillGain} points (\ci{\ThStillGain}), and it outperformed Polyp-PVT at
every threshold from 0.1 to 0.9. Polyp-PVT was, if anything, the more liberal model on these lesions, since it outlined
lesions under 1\pct{} at a median of \ThAreaPvtLtOne{} times their true area, against \ThAreaXpvtLtOne{} for
ExtentPVT, whereas both outlined large lesions at their true size (\ThAreaPvtLarge{} and \ThAreaXpvtLarge, post hoc).
Nor does the gain stem from the way Dice weighs small lesions. Under a boundary F-score with a two-pixel tolerance on a
224-pixel grid, which weighs a boundary error of a given width equally at every lesion size, ExtentPVT outperformed Polyp-PVT on the
\ThStillN{} images by \pt{\BndGain} points (\ci{\BndGain}, against \pt{\BndDiceGain} in Dice at 0.5), and in the matched zoom control
(Sect.~\ref{sec:res-dose}), zooming out the smallest lesions most instead of the largest raised the boundary F-score by \pt{\BndPmf}
points under 1\pct{} (\ci{\BndPmf}, expected results fixed before scoring).

\FloatBarrier
\section{Published methods by lesion size}\label{app:published}

We scored the released prediction maps of \RfN{} published methods on the standard benchmark of
PraNet~\cite{fan2020pranet}, which trains on \Kv{} and CVC-ClinicDB (\RfCovLtOne\pct{} of the 1,450 masks cover less
than 1\pct{} of the frame) and tests on all \RfColonN{} frames of CVC-ColonDB (the development split of Appendix~\ref{app:impl} holds
360 of them), where \RfColonLtOneShare\pct{} hold a lesion under 1\pct. The maps come from the authors' releases, from the comparison packages of the PraNet and Polyp-PVT
authors, or from the map collection of a survey~\cite{mei2025survey}. Where a method appears in two sources, \RfDupAgree{} of
\RfDupTotal{} agree to within 0.01 points, and the two differing copies of CaraNet show a similar drop. We left out
EFA-Net, whose first public version we could not date, and the Segment Anything Model, which was not trained on this
split. Years are those of each method's first public version. The analysis was planned before the maps were downloaded and is descriptive. Intervals resample the video
sequences of CVC-ColonDB and then frames. ETIS, held out in this study, was not scored.

\begin{figure}[!htb]
\centering
\includegraphics[width=\textwidth]{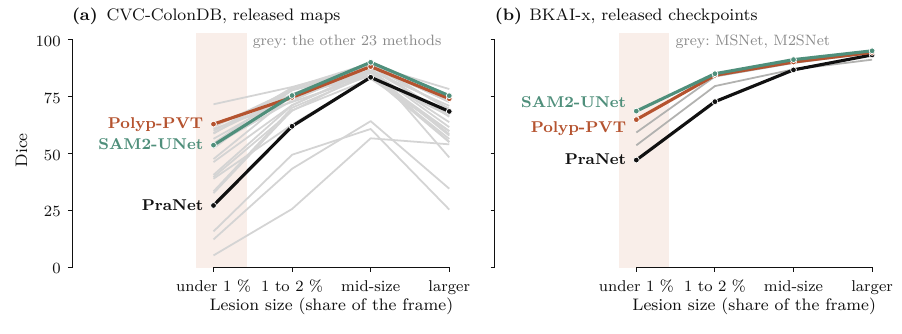}
\caption{Dice by lesion size for published methods trained on \Kv{} and CVC-ClinicDB. (a)~Released prediction maps
of all \RfN{} methods on CVC-ColonDB. (b)~Released checkpoints of \CkN{} of them, run with their authors' test code
on \Bx. PraNet, Polyp-PVT and SAM2-UNet (2024) are highlighted. Every method scores lower on lesions under 1\pct{} of the frame than at mid-size, and larger lesions fall below
mid-size only on CVC-ColonDB.}\label{fig:published}
\end{figure}

Every method scored lower on lesions under 1\pct{} than at mid-size (Fig.~\ref{fig:published}a). These
\RfColonLtOneN{} lesions come from \RfLtOneClusters{} sequence clusters, \RfLtOneBigCluster{} of them from a single
one, yet without that cluster the drop still ranged from \RfWoMin{} to \RfWoMax{} points, and on lesions under
2\pct{} every interval of the drop excluded zero. Small lesions also separate recent methods far more than mid-size
ones do. Among the \RfModN{} methods published from 2020 onwards, mid-size Dice spans only \RfModMidMin{} to
\RfModMidMax, whereas Dice under 1\pct{} spans \RfModLtOneMin{} to \RfModLtOneMax. Pooled Dice hides this, because lesions under 2\pct{}
make up \RfLtTwoShare\pct{} of the frames but gave \RfGainShareLtTwo\pct{} of Polyp-PVT's gain over PraNet. The \RfNewN{} methods from 2024 follow the same pattern. SAM2-UNet~\citep{xiong2024sam2unet}, built on
the encoder of the Segment Anything 2 foundation model, reached the highest mid-size Dice of all
(\RfSamMid) yet scored \RfSamGap{} points lower under 1\pct{} (\RfSamGapCI), and the other 2024 method scored \RfEnfGap{} points lower
(\RfEnfGapCI). The released checkpoints of \CkN{} of these methods (PraNet, MSNet, Polyp-PVT, M2SNet and SAM2-UNet),
which reproduce their released maps to within
\CkFidAll{} Dice points per image, behaved in the same way on \Bx, on which none of them was trained
(Fig.~\ref{fig:published}b). Run with their authors' test code, they scored \CkGapMin{} to \CkGapMax{} points lower
under 1\pct{} than at mid-size, every lower bound at least \CkGapLoMin, and missed \CkMissMin{} to \CkMissMax\pct{} of
these lesions, against at most \CkMidMissMax\pct{} at mid-size.

\textbf{ExtentPVT's training on this split.} At the published training length of 100 epochs (three seeds, planned
before training), our Polyp-PVT
matched the published model on CVC-ColonDB (Dice \PhPlainAll{} against \PhPubAll), and ExtentPVT, trained for the same length,
exceeded our Polyp-PVT under 1\pct{} on \Bx{} by \pt{\PhBxLtOne} Dice points (\ci{\PhBxLtOne}), in every seed, while lowering the share of these lesions missed from
\PhBxMissPlain{} to \PhBxMissFull\pct{} and the share of frames with a false region from \PhSpurPlain{} to
\PhSpurFull\pct. On CVC-ColonDB, whose \RfColonLtOneN{} lesions under 1\pct{} fall in only \RfLtOneClusters{} sequence
clusters (\RfLtOneBigCluster{} in a single one), the difference was \PhCdLtOne.

\FloatBarrier
\section{Example frames and extent per lesion}\label{app:examples}

\textbf{Selection of the example frames.} The images in Fig.~\ref{fig:polypgen}a lie nearest the 10th, 50th and
90th percentiles of the per-image Dice gain of ExtentPVT over Polyp-PVT, averaged over three seeds, among the
\ExStillBandN{} \Bx{} images whose lesion covers less than 1\pct{} of the frame, and each tile shows seed 1. ExtentPVT
raised Dice on \ExGainUpN{} of these images. Figure~\ref{fig:teaser}a shows the
images at the 25th, 50th and 75th percentiles of Dice among the \CliffSmallN{} small lesions and the image nearest the
median of each larger band, and the restoration pair in Fig.~\ref{fig:cause}b lies at the median target extent.
The illustrative overview frame in Fig.~\ref{fig:extentpvt}b was chosen for clarity after the held-out evaluation was
complete, and Fig.~\ref{fig:extentpvt}c shows ExtentPVT on the median case of Fig.~\ref{fig:polypgen}a. We show no image from the held-out PolypGen centres. Multi-channel feature
maps are drawn from their three leading principal components over spatial positions, each rescaled to its
1st to 99th percentile range and mapped to red, green and blue.

\textbf{Extent per frame and per lesion.} In Fig.~\ref{fig:atlas}, each annotated frame of a video dataset counts
once, and for box-annotated datasets the plotted extent is that of the box, which covers more of the frame than the
lesion inside it. For the held-out PolypGen centres, only the label counts were used.

\textbf{What the size audit requires.} Tight boxes suffice if they are read at a cut-off of $4/\pi$\pct{} of the frame,
the extent at which the ellipse inscribed in a box covers 1\pct. On eight still-image sets, boxes derived from the
masks gave the share of lesions under 1\pct{} to within \AuBoxMaxDiff{} points of the masks, whereas read at 1\pct{}
they understate it (\AuBxBox{} against \AuBxFull\pct{} on \Bx), so the box-based video rows of Fig.~\ref{fig:atlas} are
conservative. About 100 labelled frames suffice if they come from many procedures. In 95\pct{} of random samples of
100 \Bx{} frames, the share under 1\pct{} lay between \AuBxLo{} and \AuBxHi\pct{} (\AuBxFull\pct{} on all 899), whereas
samples of 100 frames drawn as whole sequences from the 380 CVC-ColonDB frames fell to the level of \Kv{} (1\pct{} or
less) in \AuColHundred\pct{} of draws (\AuColTwoHundred\pct{} at 200 frames), because small lesions cluster by
procedure (development data, labels only).

\FloatBarrier
\section{Robustness of the size effect}\label{app:robust}

Small lesions may differ from larger ones in more than their extent. They may be fainter, filmed in poorer frames,
placed off centre or cut off by the edge of the image, and the extent of a frame also depends on its dark border and on
how many lesions it holds. We therefore examined, on the development sets and after the main analyses (post hoc,
descriptive), whether any of these properties, or the choice of cut-off, could account for Polyp-PVT's small-lesion
drop or for ExtentPVT's gain. None could. Every value uses the stored per-image Dice of the five seeds of each model at
threshold 0.5, and intervals resample the image clusters of Appendix~\ref{app:impl}.

\begin{figure}[!htb]
\centering
\includegraphics[width=\textwidth]{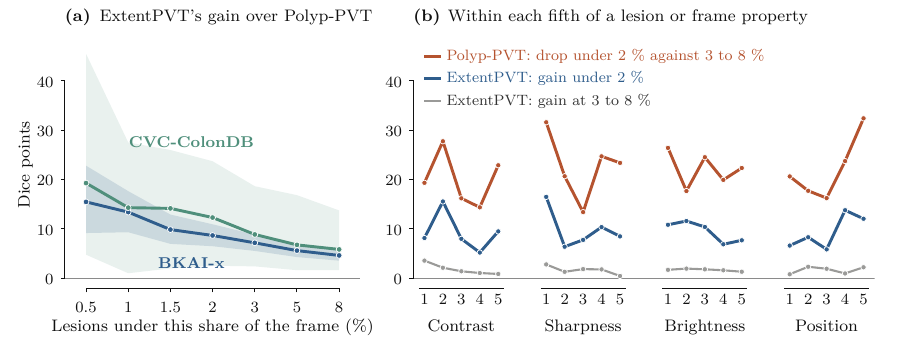}
\caption{Robustness of the size effect on development data (post hoc, descriptive). (a)~ExtentPVT's gain over
Polyp-PVT on lesions under each share of the frame, with 95\pct{} intervals. (b)~Within each fifth of lesion contrast,
frame sharpness, frame brightness and lesion position (\RbN{} images of \Bx{}, CVC-ColonDB and CVC-ClinicDB),
Polyp-PVT's drop from lesions of 3~to~8\pct{} of the frame to lesions under 2\pct, and ExtentPVT's gain on
each.}\label{fig:robust}
\end{figure}

\textbf{Lesion contrast, frame quality and position.} On the \RbN{} test images of \Bx{}, CVC-ColonDB and CVC-ClinicDB,
we measured each lesion's contrast with the surrounding mucosa (CIE76 colour distance to a ring around the lesion), the
sharpness (log variance of the Laplacian) and brightness (mean grey level) of each frame's visible field (the frame
without its dark border), and the
distance of each lesion from the centre of that field. Small lesions are indeed fainter, as \RbConLowN{} lesions
under 2\pct{} of the frame fall in the lowest fifth of contrast and only \RbConHighN{} in the
highest. Frame sharpness, brightness and lesion position, however, barely vary with extent (Spearman correlations
\RbRhoSharp, \RbRhoBright{} and \RbRhoPos). Within every fifth of each of the four properties, Polyp-PVT scored lesions
under 2\pct{} between \RbDropMin{} and \RbDropMax{} Dice points below lesions of 3~to~8\pct{} of the frame, which lie
within the mid-size range of Sect.~\ref{sec:design}, and ExtentPVT's gain under 2\pct{} exceeded its gain at 3~to~8\pct. Adjusting for any of the four properties moved Polyp-PVT's
deficit under 1\pct{} by less than 2 of its \RbDefAbs{} points and left ExtentPVT's gain unchanged
(Table~\ref{tab:robust}, Fig.~\ref{fig:robust}b). The rescaling experiments of Sects.~\ref{sec:res-cause} and~\ref{sec:res-dose}, which change
the extent of the same lesions and leave their colour and texture as they were, give the direction of the effect.

\textbf{Frame edge, dark border and several lesions per frame.} Small extent here means a small or distant polyp, not
one cut off by the frame, as only \RbEdgeSmallN{} of the \RbEdgeSmallAll{} lesions under 2\pct{} (\RbEdgeSmallPct\pct)
touch the edge of the visible field, against \RbEdgeLargePct\pct{} of those over 8\pct. Without them, ExtentPVT's gain
under 2\pct{} on the three sets together was \pt{\RbEdgeGain} points (\ci{\RbEdgeGain}), against \pt{\RbEdgeGainAll} with them.
Measuring extent against the visible field rather than the whole frame, with the field taken as its convex hull (a
median of \RbFovMin{} to \RbFovMax\pct{} of the frame in Kvasir-SEG, \Bx{} and CVC-ColonDB), leaves the training
deficit in place, with \RbFovKv\pct{} of the Kvasir-SEG training images having lesions covering less than 2\pct{} of the
field, against \RbFovBx\pct{} of the \Bx{} images and \RbFovCol\pct{} of the CVC-ColonDB images. On these lesions,
ExtentPVT's gain was \pt{\RbFovGainBx} points on \Bx{} (\ci{\RbFovGainBx}, \RbFovNBx{} images) and \pt{\RbFovGainCol}
on CVC-ColonDB (\ci{\RbFovGainCol}, \RbFovNCol{} images), against \pt{\BndDiceGain} and \pt{\RbFrameGainCol} by frame.
Finally, \RbMultiN{} of the 899 \Bx{} frames hold more than one lesion, and CVC-ColonDB has none. On the
\RbSingleN{} \Bx{} frames with a single lesion under 2\pct{} of the frame, the gain was \pt{\RbSingleGain} points
(\ci{\RbSingleGain}).

\textbf{Cut-off.} The gain does not hinge on where the line for a small lesion is drawn. It grows steadily as lesions
shrink, from \RbCutHiBx{} points on lesions under 8\pct{} of the frame to \RbCutLoBx{} under 0.5\pct{} on \Bx{},
and from \RbCutHiCol{} to \RbCutLoCol{} on CVC-ColonDB, with an interval above zero at each of seven cut-offs from
0.5 to 8\pct{} on both sets (Fig.~\ref{fig:robust}a, where shared lesions make these intervals non-independent).

\textbf{Misses.} Nor did ExtentPVT exchange one miss for another. When each of its seeds was paired with the Polyp-PVT seed of
the same index, it found \RbRescBx{} lesions under 2\pct{} of the frame on \Bx{} that Polyp-PVT had missed while newly
missing \RbHarmBx, and on CVC-ColonDB it found \RbRescCol{} while newly missing \RbHarmCol{} (counts summed over the
five pairs of seeds, with a lesion missed when its Dice is below 10). It found more than it newly missed at every pair of
seeds, and its new misses were fewer than the \RbChurnBx{} and \RbChurnCol{} that merely retraining Polyp-PVT with
another seed produces on the same lesions. The reduction in misses also held under stricter standards for a found
lesion. When a lesion counted as missed below a Dice of 25 or 50 instead of 10, ExtentPVT missed about half as many
lesions under 2\pct{} as Polyp-PVT, on \Bx{} (\RbStrictBxXa{} against \RbStrictBxPa\pct{} and \RbStrictBxXb{} against
\RbStrictBxPb\pct) and on CVC-ColonDB (\RbStrictColXa{} against \RbStrictColPa\pct{} and \RbStrictColXb{} against
\RbStrictColPb\pct), with every interval of the difference below zero.

\textbf{Found lesions.} With the same pairing of seeds, the lesions that both models found were also outlined
better. On the \Bx{} lesions under 2\pct{} of the frame that both found (Dice of 10 or more), ExtentPVT's gain was
\pt{\RbFoundBx} points (\ci{\RbFoundBx}, \RbFoundBxX{} against \RbFoundBxP), and on those under 1\pct{} it was
\pt{\RbFoundBxOne} (\ci{\RbFoundBxOne}).

\begin{table}[!htb]
\centering
\caption{Polyp-PVT's deficit on lesions under 1\pct{} of the frame against lesions of 3~to~8\pct, and
the same comparison for ExtentPVT's gain over Polyp-PVT, without and with adjustment for one lesion or frame property at
a time (post hoc, descriptive, on \RbN{} development images of \Bx{}, CVC-ColonDB and CVC-ClinicDB). Linear regression of
per-image Dice, averaged over five seeds, on size group (under 1, 1 to 2, 2 to 3, 3 to 8 and over 8\pct) and test
set, with the property in quintiles, and 95\pct{} intervals
from 2,000 draws over image clusters. The contrast row uses the \RbConN{} images with a contrast value, on which the
unadjusted deficit is \RbDefConUn{} and the gain \RbGainConUn, while contrast in deciles or as a quadratic in its
logarithm gives \RbDefConDec{} and \RbDefConLog{} (gain \RbGainConDec{} and \RbGainConLog).}\label{tab:robust}
\begin{tabular}{@{}L{0.28\textwidth}L{0.33\textwidth}L{0.33\textwidth}@{}}
\toprule
Adjusted for & Polyp-PVT: under 1\pct{} minus 3 to 8\pct & ExtentPVT's gain: under 1\pct{} minus 3 to 8\pct \\
\midrule
None & \RbDefNone & \RbGainNone \\
Lesion contrast & \RbDefCon & \RbGainCon \\
Frame sharpness & \RbDefSharp & \RbGainSharp \\
Frame brightness & \RbDefBright & \RbGainBright \\
Lesion position & \RbDefPos & \RbGainPos \\
\bottomrule
\end{tabular}
\end{table}

\end{document}